\documentclass[11pt,twoside]{article}

\usepackage{float}
\usepackage{amsmath}
\usepackage{amssymb}
\usepackage{amsthm}
\usepackage{graphicx}
\usepackage{multirow}
\usepackage{threeparttable}
\usepackage{xcolor}
\usepackage[figuresright]{rotating}
\usepackage{booktabs}
\usepackage{pifont}
\usepackage{tabularx}
\usepackage{adjustbox}
\usepackage{makecell}
\usepackage{longtable}
\usepackage{stmaryrd}
\usepackage{soul}
\usepackage{lineno}
\usepackage{pgfplots}
\usepackage[hidelinks, linkcolor=red, citecolor=blue]{hyperref}
\usepackage{enumitem}
\renewcommand{\paragraph}{\roman{paragraph}}
\usepackage[
  a4paper,
top=0.85in,
bottom=0.9in,
left=0.95in,
right=0.95in,
headheight=12pt,
headsep=12pt,
footskip=24pt
]{geometry}
\usepackage{microtype}
\makeatletter
\renewcommand\title[1]{\gdef\@title{\reset@font\Large\bfseries #1}}
\renewcommand\section{\@startsection {section}{1}{\z@}%
                                   {-3.5ex \@plus -1ex \@minus -.2ex}%
                                   {2.3ex \@plus.2ex}%
                                   {\normalfont\large\bfseries}}
\renewcommand\subsection{\@startsection{subsection}{2}{\z@}%
                                     {-3ex\@plus -1ex \@minus -.2ex}%
                                     {1.5ex \@plus .2ex}%
{\normalfont\normalsize\bfseries}}
\renewcommand\subsubsection{\@startsection{subsubsection}{3}{\z@}%
                                     {-2.5ex\@plus -1ex \@minus -.2ex}%
                                     {1.5ex \@plus .2ex}%
{\normalfont\normalsize\bfseries}}
\def\@runningauthor{}\newcommand{\runningauthor}[1]{\def\runningauthor{#1}}
\def\@runningtitle{}\newcommand{\runningtitle}[1]{\def\runningtitle{#1}}
\renewcommand{\ps@plain}{%
\renewcommand{\@evenhead}{\footnotesize\scshape \hfill\runningauthor\hfill}
\renewcommand{\@oddhead}{\footnotesize\scshape \hfill\runningtitle\hfill}}
\g@addto@macro\bfseries{\boldmath}
\makeatother

\numberwithin{equation}{section}
\newtheorem{theorem}{Theorem}[section]
\newtheorem{lemma}[theorem]{Lemma}
\newtheorem{corollary}[theorem]{Corollary}
\theoremstyle{definition}
\newtheorem{definition}[theorem]{Definition}
\newtheorem{example}[theorem]{Example}
\newtheorem{problem}{Problem}
\theoremstyle{remark}

\newcommand{\F}{\mathbb{F}}
\newcommand{\Z}{\mathbb{Z}}
\newcommand{\Q}{\mathbb{Q}}
\newcommand{\Tr}{\mathrm{Tr}}
\newcommand{\wt}{\mathrm{wt}}

\newcommand{\cC}{\mathcal{C}}
\newcommand{\cK}{\mathcal{K}}
\newcommand{\cO}{\mathcal{O}}
\newcommand{\cE}{\mathcal{E}}
\newcommand{\cZ}{\mathcal{Z}}

\newcommand{\sdig}{\mathrm{ds}}
\newcommand{\C}{\mathbb{C}}

\begin{document}

\title{Record-Breaking Binary Codes From Kloosterman Sums}

\author{Yang Li\thanks{School of Physical and Mathematical Sciences, Nanyang Technological University, Singapore 637371, Singapore. E-mail:~{yanglimath@163.com}.},
\and Shitao Li\thanks{School of Internet, Anhui University, Hefei, Anhui 230039, China. E-mail:~{lishitao0216@163.com}.},
\and Zhonghua Sun\thanks{School of Mathematics, Hefei University of Technology, Hefei, Anhui, 230601, China. E-mail:~{sunzhonghuas@163.com}.}}

\date{}

\maketitle

\begin{abstract}
One of the most fundamental problems in coding theory is to determine the largest minimum distance of a code with a given length and dimension.
In this paper, we construct $38$ binary codes of dimensions $18$ and $19$ and lengths $189\le n\le 216$ from two explicit families of codes 
with closed-form lower bounds derived from partial Kloosterman sums.
These families are obtained from the dual of the Melas code by adjoining vectors that are constant on the cosets of a certain multiplicative subgroup.
The minimum distances of these $38$ codes exceed the best known records in Grassl's code table  
by $4$ in $5$ cases, by $3$ in $4$ cases, by $2$ in $19$ cases, and by $1$ in $10$ cases. 
\end{abstract}


\medskip


\section{Introduction}\label{sec:intro}

Let $\F_2=\{0,1\}$ be the finite field with two elements. The weight $\wt(\mathbf c)$ of a vector $\mathbf c\in\F_2^n$ is the number of 
nonzero coordinates of $\mathbf c$. A binary linear $[n,k,d]_2$ code is a $k$-dimensional subspace of $\F_2^n$ whose nonzero vectors have minimum weight $d$. Since all codes considered in this paper are linear, we omit the word ``linear'' in the rest of the paper for simplicity. 
The dimension $k$ measures how much information the code carries, and the minimum distance $d$ measures how many errors it can correct. 
Therefore, a large dimension and a large minimum distance are preferable for a fixed length, but they are competing goals, 
which leads to the following problem.

\begin{problem}\label{prob:dnk}
For given integers $n\ge k\ge 1$, determine the largest integer $d(n,k)$ such that an $[n,k,d(n,k)]_2$ code exists.
\end{problem}

\subsection{\texorpdfstring{Previous results}{Previous results}}

Although Problem~\ref{prob:dnk} is easy to state, it is very hard to solve in general. Many bounds, such as the Singleton, Griesmer, Plotkin and linear programming bounds, restrict the parameters, but for most $(n,k)$ they are not attained by the best known codes. Baumert and McEliece \cite{Note-Griesmer} determined $d(n,k)$ for fixed $k$ and all sufficiently large $n$, and hence, for every fixed $k$, only finitely many values are unknown. A complete answer is known only for $k\le 8$. Specifically, Baumert and McEliece \cite{Note-Griesmer} settled the case $k\le 6$, van Tilborg \cite{k=7} the case $k=7$, and Bouyukliev, Jaffe and Vavrek \cite{k=8-IT} the case $k=8$.
Moreover, Vardy \cite{Vardy1997} showed that computing the minimum distance of a given binary code is NP-hard. 
The code table \cite{Grassl2026} maintained by Grassl records a lower and an upper bound on $d(n,k)$ for every pair $(n,k)$ with $n\le 256$, 
where the lower bound comes from an explicit code and the upper bound from a nonexistence argument using a certain bound. 
Hence, a lower bound can be improved only by explicitly constructing a code that beats the best known one.

Note that good binary codes of moderate length can be derived from cyclic and trace codes, quasi-cyclic and quasi-twisted codes, group codes, 
(generalized) concatenated codes \cite{BZ1974,Zinoviev1976}, Construction~X \cite{SRC1972} and its refinements \cite{BE1999}, 
and other propagation rules including puncturing, shortening, and lengthening operations \cite{MS1977}. 
Most recent improvements of the binary code table combine these tools with computer searches. 
Aydin \emph{et al.}\ \cite{AydinCM2017} obtained new binary codes by searching quasi-cyclic codes and adding further rows to their generator matrices, 
and Pandey \emph{et al.}\ \cite{Pandey2022} found record codes among binary two-generator quasi-twisted codes. 
More improvements based on similar searches, Construction~X and the propagation rules can be found in \cite{Chen2018,Akre2023,Chen2023}. 
Further records also come from punctured and shortened BCH codes \cite{Ohara2022}, group codes \cite{Yu2024} and computer classifications of codes \cite{Kurz2021,Chubenko2024}. 
Very recently, Seddas \emph{et al.}\ \cite{Seddas2026} evolved construction programs with large language models (LLMs) 
and found seven binary codes of dimensions $20$ to $22$ and lengths $172$ to $200$ that improve Grassl's code table. 
Despite these improvements, the exact values of $d(n,k)$ are still unknown for most pairs $(n,k)$ in \cite{Grassl2026}. 
Moreover, in these constructions, the minimum distance is in general known only after enumerating all codewords, 
and this enumeration must be repeated for every target length and every set of deleted coordinates if the puncturing or shortening operation is involved.

\subsection{\texorpdfstring{Our approach and results}{Our approach and results}}

We construct explicit families of binary codes of dimensions $18$ and $19$ with closed-form lower bounds on their minimum distances, 
which directly yield 38 explicit binary codes of lengths near $200$ with larger minimum distances compared to the corresponding ones in \cite{Grassl2026}.

Let $r\ge 2$ be an integer and let $q=4^{2r}$. Our starting point is the dual code $\cC_0$ of the Melas code of length $q-1$ with the trace expression in \eqref{eq:C0}. 
Let $H$ be the subgroup of $\F_q^\times$ of index $(4^r-1)/3$. 
We enlarge $\cC_0$ by the indicator vectors of the cosets of $H$, 
puncture at some cosets and a few further coordinates, and append auxiliary coordinates as in 
a generalized Construction~X (see Definition~\ref{def:Xgen}). 
Here, the indicator vector of a coset of $H$ denotes the vector indexed by $\F_q^\times$ 
whose coordinates are equal to $1$ at the elements of this coset and equal to $0$ at all other elements of $\F_q^\times$. 
This gives the family of binary codes $\cC_D(V,\Phi)$ in Definition~\ref{def:codes}, 
where $D$ is the set of coordinates, 
$V$ is a binary code whose coordinates correspond to the cosets of $H$ that meet $D$, 
and $\Phi$ is a linear map on $V$. 
Our further main results can be summarized as follows. 
\begin{itemize}
\item We show in Lemma~\ref{lem:weight} that the weight of every codeword of $\cC_D(V,\Phi)$ 
is determined by a signed sum of the partial Kloosterman sums over the intersections of $D$ with the cosets of $H$. 
Hence, the minimum distance of $\cC_D(V,\Phi)$ reduces to the joint distribution of these sums.
In Theorem~\ref{thm:congruence}, we prove that the partial Kloosterman sums over the cosets of $H$ are 
congruent modulo $16$ for every $r\ge 2$. Combined with the Weil bound, 
this congruence gives lower bounds on the minimum distances of our codes $\cC_D(V,\Phi)$, and 
Theorem~\ref{thm:general} presents the complete parameters.

\item For $r=2$, we exactly determine the joint distribution of the partial sums in Theorem~\ref{thm:split} 
and deduce in Corollary~\ref{cor:cosets} the minimum distance of the code with $V=\{\mathbf 0\}$ and the minimum weights of the 
cosets of this code that we need. With Lemma~\ref{lem:profile}, we then control how much these weights drop when further coordinates in one coset of $H$ are punctured.

\item Together, these results finally give two explicit families of binary codes of dimensions $18$ and $19$
with closed-form lower bounds on their minimum distances in Theorems~\ref{thm:k18} and~\ref{thm:k19}. 
Note also that our bounds are explicit and they are shown to be tight in several cases. 
Hence, they replace the enumeration of the codewords of each code, unlike the general method mentioned above for obtaining improved binary codes.  
From these families, we directly obtain $38$ explicit binary codes whose minimum distances exceed the corresponding lower bounds in \cite{Grassl2026} by $4$ in $5$ cases, by $3$ in $4$ cases, by $2$ in $19$ cases and by $1$ in $10$ cases. 
\end{itemize}

\subsection{\texorpdfstring{Organization}{Organization}}
After the introduction, Section~\ref{sec:prelim} collects known facts on codes and character sums. 
Section~\ref{sec:codes} defines the code $\cC_D(V,\Phi)$, proves the weight formula, and determines how the weights change when the set $D$ is reduced.
For every $r\ge 2$, Section~\ref{sec:kloosterman} determines the lengths and the dimensions of $\cC_D(V,\Phi)$, proves the congruence modulo $16$, and gives lower bounds on their minimum distances. 
Section~\ref{sec:r2} focuses on the case where $r=2$, determines the joint distribution of the partial sums, 
derives closed-form lower bounds on the minimum distances, and presents the $38$ improved codes.
Finally, Section~\ref{sec:conclusion} concludes this paper.

\section{Preliminaries}\label{sec:prelim}

\subsection{Linear codes and a generalized Construction~X}\label{sec:prelim-codes}

Quaternary $[n,k,d]_4$ codes are defined in the same way as the binary $[n,k,d]_2$ codes in Section~\ref{sec:intro}, with $\F_4$ in place of $\F_2$. For a code $\cC\ne\{\mathbf 0\}$, we write $d(\cC)$ for its minimum distance.
Let $\mathbf c=(c_y)_{y\in U}$ be a vector indexed by a set $U$, where $c_y$ denotes the coordinate of $\mathbf c$ at $y$, and let $U'\subseteq U$. 
We write $\mathbf c|_{U'}$ for the restriction of $\mathbf c$ to the coordinates in $U'$. Puncturing an $[n,k,d]_2$ code with $d\ge 2$ at one coordinate gives an $[n-1,k,\ge d-1]_2$ code (see \cite{MS1977}). We write $[\,\cdot\,]$ for the indicator of a statement. For example, $[x\ne 0]$ is $1$ if $x\ne 0$ and $0$ otherwise.

The codes of this paper are motivated by the construction idea used in \cite[Section~3]{BE1999}, 
which we restate in our notation and call a generalized Construction~X. 

\begin{definition}\label{def:Xgen}
Let $\cC_2\subseteq\cC_1\subseteq\F_2^n$ be binary codes of dimensions $k_2$ and $k_1$, 
and let $\Phi:\cC_1/\cC_2\to\F_2^\ell$ be an $\F_2$-linear map. 
A generalized Construction~X gives the code 
\[
\cC_X(\Phi)=\bigl\{(\mathbf c,\Phi(\mathbf c+\cC_2)):\, \mathbf c\in\cC_1\bigr\}\subseteq\F_2^{n+\ell}.
\]
\end{definition}

If $\Phi$ is injective and its image has parameters $[\ell,k_1-k_2,d']_2$, 
then $\cC_X(\Phi)$ is the code obtained from $\cC_2\subseteq\cC_1$ by the usual Construction~X with this auxiliary code, 
and it has parameters $[n+\ell,k_1,\ge\min\{d(\cC_2),d(\cC_1)+d'\}]_2$ by \cite{SRC1972}. 
In this paper, the cosets of $\cC_2$ have different minimum weights, and only some of them need to be raised. 
We therefore allow an arbitrary linear map. 
For a coset $\mathbf x+\cC_2\in\cC_1/\cC_2$, we write $\mu(\mathbf x+\cC_2)=\min\{\wt(\mathbf c):\, \mathbf c\in\mathbf x+\cC_2\}$ for its minimum weight. The next lemma shows that the length and the dimension of Construction~X carry over to Definition~\ref{def:Xgen}, and it expresses the minimum distance exactly through the minimum weights of the cosets of $\cC_2$.

\begin{lemma}\label{lem:Xgen}
Suppose that $\cC_2\ne\{\mathbf 0\}$. Then $\cC_X(\Phi)$ has parameters $[n+\ell,k_1,d]_2$, where
\[
d=\min\Bigl\{d(\cC_2),\ \min\bigl\{\mu(\mathbf x+\cC_2)+\wt(\Phi(\mathbf x+\cC_2)):\, \mathbf x\in\cC_1\setminus\cC_2\bigr\}\Bigr\},
\]
and the inner minimum is omitted if $\cC_1=\cC_2$.
\end{lemma}

\begin{proof}
The map $\mathbf c\mapsto(\mathbf c,\Phi(\mathbf c+\cC_2))$ is linear, and it is injective, 
since a codeword is determined by its first $n$ coordinates. Hence, $\cC_X(\Phi)$ has dimension $k_1$. 
We sort the nonzero codewords by the coset of $\cC_2$ that contains $\mathbf c$. 
The codewords with $\mathbf c\in\cC_2$ are the vectors $(\mathbf c,\mathbf 0)$ and their nonzero weights are those of $\cC_2$. 
For $\mathbf x\in\cC_1\setminus\cC_2$, the auxiliary part $\Phi(\mathbf x+\cC_2)$ is the same for all 
$\mathbf c\in\mathbf x+\cC_2$. Hence, the smallest weight of a codeword with $\mathbf c\in\mathbf x+\cC_2$ is 
$\mu(\mathbf x+\cC_2)+\wt(\Phi(\mathbf x+\cC_2))$. 
The formula then follows by taking the minimum over all cosets.
\end{proof}

\subsection{Kloosterman sums, Gauss sums and Stickelberger's theorem}\label{sec:prelim-sums}

Let $q=2^m$ with even $m$. Then $\F_4=\{0,1,\omega,\omega^2\}\subseteq\F_q$, where $\omega$ is a primitive element of $\F_4$. 
We respectively write $\Tr_{q/4}$ and $\Tr_{q/2}$ for the trace maps from $\F_q$ onto $\F_4$ and $\F_2$, 
and write $\Tr_{4/2}(y)=y+y^2$ for the trace from $\F_4$ onto $\F_2$. Let $\chi(x)=(-1)^{\Tr_{q/2}(x)}$ 
be the canonical additive character of $\F_q$. The Kloosterman sum of $u\in\F_q^\times$ is defined as 
\[
K(u)=\sum_{y\in\F_q^\times}\chi(y+u/y).
\]
The values of the Kloosterman sums over a field of characteristic $2$ were determined by Lachaud and Wolfmann \cite{LW1990}.  

\begin{lemma}[{\cite{LW1990}}]\label{lem:LW}
The set $\{K(u):\, u\in\F_q^\times\}$ consists of all integers congruent to $-1$ modulo $4$ in the interval $[-2^{m/2+1}+1,\,2^{m/2+1}+1]$.
\end{lemma}

We next recall Gauss sums and their divisibility by $2$. Let $\psi:\F_q^\times\to\C^\times$ 
be a multiplicative character of $\F_q^\times$. Its values are $(q-1)$th roots of unity. 
The Gauss sum of $\psi$ is defined as 
\[
G(\psi)=\sum_{x\in\F_q^\times}\psi(x)\chi(x).
\]
Since $\chi$ takes the values $\pm 1$, the sum $G(\psi)$ lies in $\Z[\zeta_{q-1}]$, where $\zeta_{q-1}$ is a primitive $(q-1)$th root of unity.
To measure the divisibility of Gauss sums by $2$, let $\mathfrak p$ be a prime ideal of $\Z[\zeta_{q-1}]$ containing $2$ 
and let $v_{\mathfrak p}$ be the $\mathfrak p$-adic valuation. Since $q-1$ is odd, $2$ is unramified in $\Q(\zeta_{q-1})$, and the polynomial $X^{q-1}-1$ has no repeated roots modulo $2$. Hence, the ideal $(2)$ is a product of distinct prime ideals, $v_{\mathfrak p}(2)=1$, and the $(q-1)$th roots of unity are distinct modulo $\mathfrak p$. The residue field $\Z[\zeta_{q-1}]/\mathfrak p$ has $2^m$ elements, since $m$ is the order of $2$ modulo $q-1$. Hence, it is isomorphic to $\F_q$, and we fix such an isomorphism. It follows that reduction modulo $\mathfrak p$ maps the $(q-1)$th roots of unity bijectively onto $\F_q^\times$. The inverse map is a multiplicative character $\omega_{\mathfrak p}$, the Teichm\"uller character, and it is determined by $\omega_{\mathfrak p}(x)\equiv x\pmod{\mathfrak p}$. Since $\omega_{\mathfrak p}$ is injective, it generates the cyclic group of characters of $\F_q^\times$. Thus, every character equals $\omega_{\mathfrak p}^{-j}$ for some integer $j$, which is unique modulo $q-1$.
For an integer $j$, let $\sdig(j)$ be the number of ones in the binary expansion of the residue of $j$ in 
$\{0,1,\dots,q-2\}$. For instance, $\sdig(0)=0$. 
The following lemma is a consequence of Stickelberger's theorem.

\begin{lemma}[{\cite[Lemma~6.11 and Proposition~6.13]{Washington1997}}]\label{lem:stickelberger}
For every integer $j$, $v_{\mathfrak p}\bigl(G(\omega_{\mathfrak p}^{-j})\bigr)=\sdig(j)$.
\end{lemma}

For a multiplicative character $\eta$ and $a,b\in\F_q$, the twisted Kloosterman sum is given by
\[
K(\eta,a,b)=\sum_{y\in\F_q^\times}\eta(y)\chi(ay+b/y), 
\]
which satisfies the following Weil bounds.

\begin{lemma}[{{\cite[Theorem~4.1.1]{Katz1988}, \cite[Theorem~5.11]{Lidl1997}}}]\label{lem:weilbound}
If $\eta$ is nontrivial, then
\[
|K(\eta,a,b)|\le 2\sqrt q\ \text{for}\ ab\ne 0\ \text{and}\ |K(\eta,a,0)|=|G(\eta)|=\sqrt q\ \text{for}\ a\ne 0.
\]
\end{lemma}

\section{Our codes and their properties}\label{sec:codes}

In this section, we let $q=2^m$ with even $m$. We start from the dual code $\cC_0$ of the Melas code, 
with the trace expression  
\begin{equation}\label{eq:C0}
\cC_0=\bigl\{(\Tr_{q/2}(ay+b/y))_{y\in\F_q^\times}:\, a,b\in\F_q\bigr\}. 
\end{equation}
For $m\ge 4$, we know from \cite{LW1990} that $\cC_0$ has parameters $[q-1,\,2m,\,2^{m-1}-2^{m/2}]_2$. 
We modify it in the following three steps to obtain our codes.
\begin{itemize}
\item We keep only the coordinates of $\cC_0$ indexed by a union of cosets of $\F_4^\times$ in $\F_q^\times$, that is, we puncture $\cC_0$ at all other coordinates. Then we partition the kept coordinates into blocks, each of which is again a union of cosets of $\F_4^\times$.
\item We enlarge the resulting code by vectors that are constant on every block. The values of such a vector on the blocks form a binary vector indexed by the blocks, and we take these binary vectors from a fixed binary code.
\item We append to every codeword auxiliary coordinates whose values depend only on the block-constant vector added in the second step, as in the generalized Construction~X in Definition~\ref{def:Xgen}.
\end{itemize}
After the construction, we express the weight of every codeword through
partial Kloosterman sums, give the dimension and the minimum distance of the codes, 
and determine how these weights change when the set of coordinates is reduced. 

\subsection{\texorpdfstring{The codes from block-constant vectors and auxiliary coordinates}{The codes from block-constant vectors and auxiliary coordinates}}\label{sec:blocks}

We call a coset $x\F_4^\times=\{x,\omega x,\omega^2x\}$ of $\F_4^\times$ in $\F_q^\times$ a \emph{triplet}, and we write $\Pi=\F_q^\times/\F_4^\times$ for the set of all triplets. For every triplet $Q\in\Pi$, we fix a representative $x_Q\in Q$. Let $D\subseteq\F_q^\times$ be a union of triplets, and let
\[
D=\bigsqcup_{i\in I}D_i
\]
be a partition of $D$ into nonempty unions of triplets, called \emph{blocks}, indexed by a nonempty finite set $I$ of integers. 
For $i\in I$, we write $\Pi_i=D_i/\F_4^\times$ for the set of triplets in the block $D_i$. Then $|D_i|=3|\Pi_i|$. 
The coordinates of $\F_2^D$ are indexed by the elements $y\in D$. 
We order them block by block, in increasing order of $i$, and we take the three elements of each triplet $Q$ consecutively, 
in the order $x_Q,\omega x_Q,\omega^2x_Q$. 
Then for $\mathbf s=(s_i)_{i\in I}\in\F_2^I$, the \emph{block-constant vector} of $\mathbf s$ is
\[
\hat{\mathbf s}=\sum_{i\in I}s_i\mathbf 1_{D_i}\in\F_2^D,
\]
where $\mathbf 1_{D_i}\in\F_2^D$ is the indicator vector of $D_i$. 
As a result, the coordinate of $\hat{\mathbf s}$ at $y$ is $\hat{\mathbf s}_y=s_i$ for all $i\in I$ and $y\in D_i$. 
We are now ready to define our codes.

\begin{definition}\label{def:codes}
For $a,b\in\F_q$ and $\mathbf s\in\F_2^I$, we let $\mathbf c_D(a,b,\mathbf s)=\bigl(\Tr_{q/2}(ay+b/y)+\hat{\mathbf s}_y\bigr)_{y\in D}\in\F_2^D$. Let $V\subseteq\F_2^I$ be a binary code, called the \emph{label code}, and put $\cC_D(V)=\{\mathbf c_D(a,b,\mathbf s):\, a,b\in\F_q,\ \mathbf s\in V\}$. For an $\F_2$-linear map $\Phi:V\to\F_2^\ell$, we define
\[
\cC_D(V,\Phi)=\bigl\{\mathbf c_D(a,b,\mathbf s)\,\|\,\Phi(\mathbf s):\, a,b\in\F_q,\ \mathbf s\in V\bigr\},
\]
where $\|$ denotes concatenation and the last $\ell$ coordinates $\Phi(\mathbf s)$ of $\cC_D(V,\Phi)$ are called the \emph{auxiliary coordinates}.
\end{definition}

Note that $\cC_D(\{\mathbf 0\})\subseteq \cC_D(V)$ coincides with the code $\cC_0$ in \eqref{eq:C0} punctured at the coordinates in $\F_q^\times\setminus D$.
Since $\mathbf c_D(a,b,\mathbf s)=\mathbf c_D(a,b,\mathbf 0)+\hat{\mathbf s}$, 
the vector $\mathbf s$ labels the coset $\hat{\mathbf s}+\cC_D(\{\mathbf 0\})$. 
Then $\cC_D(V,\Phi)$ has length $|D|+\ell$, 
and its construction is based on the generalized Construction~X in Definition~\ref{def:Xgen} 
with $\cC_2=\cC_D(\{\mathbf 0\})$ and $\cC_1=\cC_D(V)$. 
Let $\theta_1,\dots,\theta_m$ be a basis of $\F_q$ over $\F_2$, and let $\mathbf s^{(1)},\dots,\mathbf s^{(\rho)}$ 
be a basis of $V$. 
Then $\rho=\dim(V)$ and the matrix
\[
G_\Phi=\left(\begin{array}{c|c} M & 0\\ \hline S & T\end{array}\right)
=\left(\begin{array}{c|c}
\bigl(\Tr_{q/2}(\theta_jy)\bigr)_{1\le j\le m,\ y\in D} & 0\\[2pt]
\bigl(\Tr_{q/2}(\theta_jy^{-1})\bigr)_{1\le j\le m,\ y\in D}\rule[-2.2ex]{0pt}{0pt} & 0\\
\hline
\bigl(\widehat{\mathbf s^{(k)}}_y\bigr)_{1\le k\le\rho,\ y\in D}\rule{0pt}{2.6ex} & \bigl(\Phi(\mathbf s^{(k)})\bigr)_{1\le k\le\rho}
\end{array}\right)
\]
generates $\cC_D(V,\Phi)$, where in each of $M$, $S$ and $T$ the first index labels the rows. 
Moreover, the $2m\times|D|$ matrix $M$ generates the subcode $\cC_D(\{\mathbf 0\})$, and if $D=\F_q^\times$, 
then $M$ is just a generator matrix of $\cC_0$, that is, a parity-check matrix of the Melas code.
The following example gives such a code explicitly.

\begin{example}\label{ex:blocks}
Let $q=256$ and let $\alpha$ be a primitive element of $\F_{256}$. 
The subgroup $H=\langle\alpha^5\rangle$ has order $51$ and contains $\F_4^\times=\langle\alpha^{85}\rangle$. 
Its cosets $D_i=\alpha^iH$ with $0\le i\le 4$ consist of $17$ triplets each. 
Take $D=D_0\cup D_1\cup D_2\cup D_3$ with these four blocks. Then $I=\{0,1,2,3\}$ and $|D|=204$. 
Let $V=\cE_4=\{\mathbf s\in\F_2^4:\, \wt(\mathbf s)\ \text{even}\}$ be the even-weight code with the basis $(1,1,0,0)$, $(1,0,1,0)$, $(1,0,0,1)$, 
and let $\Phi(\mathbf s)=(s_1,s_2,s_3,s_0)$. 

Then $G_\Phi$ is a $19\times 208$ matrix whose first $16$ rows are $(\Tr_{256/2}(\alpha^jy))_{y\in D}$ and $(\Tr_{256/2}(\alpha^jy^{-1}))_{y\in D}$ 
followed by four zeros, where $0\le j\le 7$. 
Its last three rows are the indicator vectors of $D_0\cup D_1$, $D_0\cup D_2$ and $D_0\cup D_3$, followed by the rows of
\[
T=\begin{pmatrix}1&0&0&1\\ 0&1&0&1\\ 0&0&1&1\end{pmatrix}.
\]
We will show in Section~\ref{sec:F256} that the code generated by $G_\Phi$ has parameters $[208,19,88]_2$, 
which improves the minimum distance of the best known $[208,19,84]_2$ code documented in \cite{Grassl2026} by $4$.
\end{example}

\subsection{\texorpdfstring{The weights through partial Kloosterman sums}{The weights through partial Kloosterman sums}}\label{sec:weight}

We now express the weights of the codewords of $\cC_D(V,\Phi)$ through partial Kloosterman sums over the blocks $D_i$. 
We start with the three coordinates of a single triplet. 
To describe them, let
\[
\cE_3=\{ (0,0,0), (1,1,0), (1,0,1), (0,1,1) \}
\]
be the even-weight $[3,2,2]_2$ code. Let $\varphi:\F_4\to \cE_3$ be the map
\[
\varphi(\lambda)=\bigl(\Tr_{4/2}(\lambda),\Tr_{4/2}(\omega\lambda),\Tr_{4/2}(\omega^2\lambda)\bigr),  
\]
where $\omega$ is a primitive element of $\F_4$. 
Then the map $\varphi$ is $\F_2$-linear satisfying $\varphi(0)=(0,0,0)$, $\varphi(1)=(0,1,1)$, $\varphi(\omega)=(1,1,0)$ and $\varphi(\omega^2)=(1,0,1)$. Hence, $\varphi$ is an $\F_2$-isomorphism from $\F_4$ onto $\cE_3$ with $\wt(\varphi(\lambda))=2$ for $\lambda\ne 0$.
For $a,b\in\F_q$, we define the function 
\[v_{a,b}(x)=\Tr_{q/4}(ax+b^2x^{-2})\ \text{for}\ x\in\F_q^\times .\]
Since $\Tr_{q/4}$ is $\F_4$-linear and $\lambda^{-2}=\lambda$ for $\lambda\in\F_4^\times$, we have
$
v_{a,b}(\lambda x)=\lambda v_{a,b}(x)\ \text{for all}\ \lambda\in\F_4^\times.
$ 
Hence, whether $v_{a,b}(x_Q)$ vanishes does not depend on the representative $x_Q$ of $Q$, and we can write
\[
Z(a,b)=\{Q\in\Pi:\, v_{a,b}(x_Q)=0\}
\]
for the zero set of $v_{a,b}$. For a set $\Pi'\subseteq\Pi$, we call
\[
\cK(\Pi')=\bigl\{(v_{a,b}(x_Q))_{Q\in\Pi'}:\, a,b\in\F_q\bigr\}
\]
the \emph{quaternary code} on $\Pi'$. It is $\F_4$-linear, as $v_{a,b}(x)=\Tr_{q/4}(ax)+\Tr_{q/4}(b'x^{-2})$ 
with $b'=b^2$ depends $\F_4$-linearly on $(a,b')$ and $b\mapsto b^2$ is a bijection of $\F_q$. 
For $a,b\in\F_q$, we write $\mathbf v_{a,b}=(v_{a,b}(x_Q))_{Q\in\Pi}\in\cK(\Pi)$. 
Then $\wt(\mathbf v_{a,b})=|\Pi\setminus Z(a,b)|$ and $\cK(\Pi')$ consists of the restrictions $\mathbf v_{a,b}|_{\Pi'}$.

The next lemma shows that the three coordinates of every codeword of $\cC_0$ in \eqref{eq:C0} 
at a triplet form a codeword of $\cE_3$, namely $\varphi(v_{a,b}(x_Q))$. 
Hence, $\cE_3$ describes every codeword of $\cC_D(V,\Phi)$ on each triplet, for every choice of $D$, $V$ and $\Phi$, 
up to adding $(1,1,1)$ on the blocks $D_i$ with $s_i=1$. 
This lemma also determines the corresponding character sum through the zero set $Z(a,b)$.

\begin{lemma}\label{lem:concat}
Let $a,b\in\F_q$ and let $Q\in\Pi$.
\begin{enumerate}[label=(\arabic*)]
\item The three coordinates of $(\Tr_{q/2}(ay+b/y))_y$ at the triplet $Q$, taken in the order $x_Q,\omega x_Q,\omega^2x_Q$, form the vector $\varphi(v_{a,b}(x_Q))$.
\item We have
\[
\sum_{y\in Q}\chi(ay+b/y)=\begin{cases}3, & \text{if } Q\in Z(a,b),\\ -1, & \text{if } Q\notin Z(a,b).\end{cases}
\]
\item If $\mathbf s\in\F_2^I$ and $Q\subseteq D_i$ with $i\in I$, then
\[
\wt\bigl(\mathbf c_D(a,b,\mathbf s)|_Q\bigr)=\begin{cases}2[Q\notin Z(a,b)], & \text{if } s_i=0,\\ 3-2[Q\notin Z(a,b)], & \text{if } s_i=1.\end{cases}
\]
Moreover, $\mathbf c_D(a,b,\mathbf s)$ has odd weight exactly on the triplets of the blocks $D_i$ with $s_i=1$.
\end{enumerate}
\end{lemma}

\begin{proof}
(1) Put $x=x_Q$ and $\xi=\Tr_{q/4}(bx^{-1})$, and let $\lambda\in\F_4^\times$. Since squaring is additive and commutes with the automorphisms of $\F_q$, we have $\xi^2=\Tr_{q/4}(b^2x^{-2})$. By the transitivity of the trace, $\Tr_{q/2}(a\lambda x)=\Tr_{4/2}(\lambda\Tr_{q/4}(ax))$ and
\[\Tr_{q/2}\bigl(b\lambda^{-1}x^{-1}\bigr)=\Tr_{4/2}(\lambda^2\xi)=\Tr_{4/2}\bigl((\lambda^2\xi)^2\bigr)=\Tr_{4/2}(\lambda\xi^2)\]
by using the facts $\lambda^{-1}=\lambda^2$ and $\lambda^4=\lambda$, as well as the invariance of $\Tr_{4/2}$ under squaring. Adding the two terms gives $\Tr_{q/2}(a\lambda x+b/(\lambda x))=\Tr_{4/2}(\lambda v_{a,b}(x))$. For $\lambda=1,\omega,\omega^2$, these are the three coordinates of $\varphi(v_{a,b}(x))$.

(2) and (3) By (1), the three coordinates of $(\Tr_{q/2}(ay+b/y))_y$ at the triplet form $\varphi(v_{a,b}(x_Q))$. 
This vector is $(0,0,0)$ if $Q\in Z(a,b)$ and has weight $2$ otherwise. Since $\chi(x)=(-1)^{\Tr_{q/2}(x)}$, 
the three character values are $1,1,1$ in the first case and $1,-1,-1$ in the second, which gives (2). 
If $s_i=0$, these three coordinates are those of $\mathbf c_D(a,b,\mathbf s)$, and hence $\wt(\mathbf c_D(a,b,\mathbf s)|_Q)=2[Q\notin Z(a,b)]$; and 
if $s_i=1$, the vector $(1,1,1)$ is added to them, which changes their weight $2[Q\notin Z(a,b)]$ into $3-2[Q\notin Z(a,b)]$. This proves (3). The last statement follows, since $2[Q\notin Z(a,b)]$ is even and $3-2[Q\notin Z(a,b)]$ is odd.
This completes the proof. 
\end{proof}

For $i\in I$ and $a,b\in\F_q$, we put
\[
\kappa_i(a,b)=\sum_{y\in D_i}\chi(ay+b/y)\ \text{and}\ w_i(a,b)=|\Pi_i\setminus Z(a,b)| .
\]
The sum $\kappa_i(a,b)$ is a \emph{partial Kloosterman sum} over the block $D_i$, and $w_i(a,b)$ is the weight of the restriction of $\mathbf v_{a,b}$ to $\Pi_i$.

\begin{lemma}\label{lem:weight}
Let $a,b\in\F_q$ and $\mathbf s\in V$. The codeword $\mathbf c_D(a,b,\mathbf s)\,\|\,\Phi(\mathbf s)$ of $\cC_D(V,\Phi)$ has weight
\begin{equation}\label{eq:weightK}
\frac12\Bigl(|D|-\sum_{i\in I}(-1)^{s_i}\kappa_i(a,b)\Bigr)+\wt(\Phi(\mathbf s)).
\end{equation}
Moreover, $\kappa_i(a,b)=3|\Pi_i|-4w_i(a,b)$, and hence the weight also equals
\begin{equation}\label{eq:weight}
\sum_{i\in I:\, s_i=0}2\,w_i(a,b)+\sum_{i\in I:\, s_i=1}\bigl(3|\Pi_i|-2\,w_i(a,b)\bigr)+\wt(\Phi(\mathbf s)).
\end{equation}
\end{lemma}

\begin{proof}
We compute the weight coordinatewise with the character $\chi$. A binary vector $\mathbf c=(c_y)_{y\in D}$ has weight $\frac12\sum_y(1-(-1)^{c_y})$, since each term is $0$ for $c_y=0$ and $2$ for $c_y=1$. For $i\in I$ and $y\in D_i$, we have $(-1)^{\Tr_{q/2}(ay+b/y)+s_i}=(-1)^{s_i}\chi(ay+b/y)$. Summing over $y\in D$ gives the first term of \eqref{eq:weightK}, and the auxiliary coordinates contribute $\wt(\Phi(\mathbf s))$.

For $i\in I$, the block $D_i$ has $|\Pi_i|-w_i(a,b)$ triplets in $Z(a,b)$ and $w_i(a,b)$ triplets outside $Z(a,b)$. 
Summing Lemma~\ref{lem:concat}(2) over these triplets immediately gives
\[
\kappa_i(a,b)=3\bigl(|\Pi_i|-w_i(a,b)\bigr)-w_i(a,b)=3|\Pi_i|-4w_i(a,b).
\]
Since $|D|=\sum_{i\in I}3|\Pi_i|$, the contribution of the block $D_i$ to the first term of \eqref{eq:weightK} is
\[
\frac12\bigl(3|\Pi_i|-(-1)^{s_i}\kappa_i(a,b)\bigr)=\begin{cases}2w_i(a,b), & \text{if } s_i=0,\\ 3|\Pi_i|-2w_i(a,b), & \text{if } s_i=1.\end{cases}
\]
This gives \eqref{eq:weight} and completes the proof.
\end{proof}

For $a,b\in\F_q$, we call
$
\mathbf w(a,b)=(w_i(a,b))_{i\in I}
$
the \emph{weight vector} of $\mathbf v_{a,b}$ with respect to the blocks. The weight vector extends the left and right weights in the split weight enumerator \cite[Chapter~5, Section~6]{MS1977} from the two halves of a vector to the blocks. By Lemma~\ref{lem:weight}, the weight of $\mathbf c_D(a,b,\mathbf s)\,\|\,\Phi(\mathbf s)$ depends on $(a,b)$ only through $\mathbf w(a,b)$. For $\mathbf s\in\F_2^I$, let
\[
\mu_D(\mathbf s)=\min\{\wt(\mathbf c_D(a,b,\mathbf s)):\, a,b\in\F_q\}
\]
be the minimum weight of the coset $\hat{\mathbf s}+\cC_D(\{\mathbf 0\})$, that is, the number $\mu(\hat{\mathbf s}+\cC_D(\{\mathbf 0\}))$ in Section~\ref{sec:prelim-codes}. 
Next, we derive the dimension and the minimum distance of $\cC_D(V,\Phi)$.

\begin{corollary}\label{cor:param}
The following statements hold.
\begin{enumerate}[label=(\arabic*)]
\item If the map $(a,b)\mapsto(v_{a,b}(x_Q))_{Q\in D/\F_4^\times}$ is injective, 
then $\dim(\cC_D(V,\Phi))=2m+\dim(V)$.
\item $d(\cC_D(V,\Phi))=
\min\Bigl\{\,2\,d\bigl(\cK(D/\F_4^\times)\bigr),\ \min\bigl\{\mu_D(\mathbf s)+\wt(\Phi(\mathbf s)):\, \mathbf s\in V\setminus\{\mathbf 0\}\bigr\}\Bigr\}.
$
\end{enumerate}
\end{corollary}

\begin{proof}
(1) Since $\Tr_{q/2}$, the map $\mathbf s\mapsto\hat{\mathbf s}$ and $\Phi$ are $\F_2$-linear, $\cC_D(V,\Phi)$ is the image of the $\F_2$-linear map $\F_q^2\times V\to\F_2^{|D|+\ell}$, $(a,b,\mathbf s)\mapsto\mathbf c_D(a,b,\mathbf s)\,\|\,\Phi(\mathbf s)$. Since $\F_q^2\times V$ has dimension $2m+\dim(V)$ over $\F_2$, it suffices to show that this map has trivial kernel. Note that this map is defined on $\F_q^2\times V$, whereas the map in the assumption of (1) is defined on $\F_q^2$ only. Suppose that $\mathbf c_D(a,b,\mathbf s)\,\|\,\Phi(\mathbf s)=\mathbf 0$. By Lemma~\ref{lem:concat}(3), $\mathbf c_D(a,b,\mathbf s)$ has odd weight on every triplet of a block $D_i$ with $s_i=1$. Since the blocks are nonempty, this forces $\mathbf s=\mathbf 0$. Then $\mathbf c_D(a,b,\mathbf 0)=\mathbf 0$, and by Lemma~\ref{lem:concat}(1), we have $\varphi(v_{a,b}(x_Q))=\mathbf 0$ for all $Q\in D/\F_4^\times$. Since $\varphi$ is injective, it follows that $v_{a,b}(x_Q)=0=v_{0,0}(x_Q)$ for all $Q\in D/\F_4^\times$. By the assumption of (1), we obtain $(a,b)=(0,0)$.

(2) By Lemma~\ref{lem:concat}(3), every codeword of $\cC_2=\cC_D(\{\mathbf 0\})$ has even weight on each triplet, whereas $\hat{\mathbf s}$ has weight $3$ on the triplets of the blocks $D_i$ with $s_i=1$. Hence, $\hat{\mathbf s}\in\cC_2$ only for $\mathbf s=\mathbf 0$, and $\mathbf s\mapsto\hat{\mathbf s}+\cC_2$ is an isomorphism from $V$ onto $\cC_1/\cC_2$, where $\cC_1=\cC_D(V)$. If we identify $\cC_1/\cC_2$ with $V$ in this way, then $\cC_D(V,\Phi)=\cC_X(\Phi)$ by Definition~\ref{def:Xgen}. Since $D$ is nonempty and $\Tr_{q/2}$ maps $\F_q$ onto $\F_2$, we have $\cC_2\ne\{\mathbf 0\}$, and hence we can apply Lemma~\ref{lem:Xgen}. For $\mathbf s=\mathbf 0$, the weights are $2\wt(\mathbf v_{a,b}|_{D/\F_4^\times})$ by \eqref{eq:weight}, and hence the code $\cC_D(\{\mathbf 0\})$ has minimum distance $2d(\cK(D/\F_4^\times))$. For $\mathbf s\ne\mathbf 0$, the coset $\hat{\mathbf s}+\cC_D(\{\mathbf 0\})$ has minimum weight $\mu_D(\mathbf s)$.
Using Lemma~\ref{lem:Xgen}, we obtain the desired result.
\end{proof}

Finally, we compare the weights of the codes $\cC_D(V,\Phi)$ for two sets $D$ that differ by some triplets. 
Note that puncturing $\cC_D(V,\Phi)$ at the three coordinates of a triplet of $D$ that is not the only triplet of its block gives $\cC_{D'}(V,\Phi)$, where $D'$ is the smaller set with the reduced blocks. By Lemma~\ref{lem:concat}(3), the cost of removing a triplet $Q\subseteq D_i$ with $i\in I$ depends on $s_i$ and on whether $v_{a,b}$ vanishes at $Q$.

\begin{lemma}\label{lem:deletion}
Let $i\in I$ and $P\subsetneq\Pi_i$ with $|P|=t$. Let $D'$ be obtained from $D$ by removing the triplets in $P$. Let $\mathbf s\in\F_2^I$ and $a,b\in\F_q$, and put $f=\wt(\mathbf c_D(a,b,\mathbf s))$.
\begin{enumerate}[label=(\arabic*)]
\item If $s_i=0$, then $\wt(\mathbf c_{D'}(a,b,\mathbf s))=f-2|P\setminus Z(a,b)|\ge f-2t$.
\item If $s_i=1$, then $\wt(\mathbf c_{D'}(a,b,\mathbf s))=f-t-2|P\cap Z(a,b)|$. Moreover,
\[
\wt(\mathbf c_{D'}(a,b,\mathbf s))\ \ge\ f-t-2\min\bigl\{t,\ |F\cap Z(a,b)|\bigr\}
\]
for every set $F$ with $P\subseteq F\subseteq\Pi_i$.
\end{enumerate}
\end{lemma}

\begin{proof}
By Lemma~\ref{lem:concat}(3), removing a triplet $Q\in P$ lowers the weight by the weight of $\mathbf c_D(a,b,\mathbf s)$ on $Q$, which is $2[Q\notin Z(a,b)]$ if $s_i=0$ and $3-2[Q\notin Z(a,b)]$ if $s_i=1$. Summing over $Q\in P$, we see that the loss is $2|P\setminus Z(a,b)|$ in case (1). In case (2), the loss is
\[
|P\setminus Z(a,b)|+3|P\cap Z(a,b)|=t+2|P\cap Z(a,b)|,
\]
and the inequality follows from $|P\cap Z(a,b)|\le\min\{t,|F\cap Z(a,b)|\}$.
\end{proof}

\section{Partial Kloosterman sums over the cosets of a subgroup}\label{sec:kloosterman}

From now on, $m=4r$ with $r\ge 2$, $q=2^{4r}=4^{2r}$, and $\alpha$ is a primitive element of $\F_q$ with $\omega=\alpha^{(q-1)/3}$. We set
\[
L=4^r+1\ \text{and}\ N=\frac{4^r-1}{3}.
\]
Then $|\Pi|=(q-1)/3=LN$. Let $H=\langle\alpha^N\rangle$ be the subgroup of index $N$ of $\F_q^\times$. It has order $3L$ and contains $\F_4^\times=\langle\alpha^{LN}\rangle$. Its cosets $D_i=\alpha^iH$ with $0\le i<N$ are unions of triplets, and we use them as blocks. Since $\alpha^N\in H$, the coset $\alpha^iH$ is defined for every integer $i$ and depends only on $i$ modulo $N$. Accordingly, the index $i$ of $D_i$ and of all quantities attached to $D_i$ is read modulo $N$.
We take $x_Q=\alpha^j$ as the representative of the triplet $Q=\alpha^j\F_4^\times$ for $0\le j<LN$. 
Then the set of triplets in $D_i$ is
\begin{equation}\label{eq:orbits}
\cO_i=D_i/\F_4^\times=\{\alpha^j\F_4^\times:\, j\equiv i\pmod N\} 
\end{equation}
and each $\cO_i$ has $L$ elements.

Recall that the quaternary code on $\Pi$ is now given by  
\begin{equation}\label{eq:Kr}
\cK_r=\cK(\Pi)=\bigl\{(v_{a,b}(x_Q))_{Q\in\Pi}:\, a,b\in\F_q\bigr\}.
\end{equation}
For the blocks $D_i$, recall that $\kappa_i(a,b)=\sum_{y\in D_i}\chi(ay+b/y)$ is the partial Kloosterman sum 
over the coset $D_i$, and $w_i(a,b)$ is the weight of $\mathbf v_{a,b}$ on $\Pi_i=\cO_i$. 
Since $|\cO_i|=L$, it follows from Lemma~\ref{lem:weight} that
\begin{equation}\label{eq:kappaw}
\kappa_i(a,b)=3L-4w_i(a,b).
\end{equation}
Here and throughout the rest of the paper, $D_i$, $\cO_i$, $\kappa_i(a,b)$ and $w_i(a,b)$ refer to the full cosets of $H$. When triplets are removed from a union of these cosets, the blocks of the resulting set $D$ are the sets $D_i\cap D$, and Lemma~\ref{lem:deletion} describes how the weights of the codewords change.

In the following, we determine the parameters of $\cK_r$ and the dimensions of the codes $\cC_D(V,\Phi)$ for these blocks based on $\cK_r$, 
and we prove that the $N$ partial sums $\kappa_i(a,b)$ are congruent modulo $16$. Combining this congruence 
with the Weil bound in Lemma~\ref{lem:weilbound}, we then obtain lower bounds on the minimum distances of $\cC_D(V,\Phi)$.

\subsection{\texorpdfstring{The quaternary code $\cK_r$ and the congruence of the partial sums}{The quaternary code K\_r and the congruence of the partial sums}}\label{sec:Kr}

The next lemma transfers classical facts on the dual code of the Melas code \cite{LW1990,SV1991} to $\cK_r$.

\begin{lemma}\label{lem:Kr}
The following statements hold.
\begin{enumerate}[label=(\arabic*)]
\item $\cK_r$ is $\F_4$-linear and has parameters $[LN,4r]_4$, where $LN=(4^{2r}-1)/3$.
\item For every nonzero $(a,b)\in\F_q^2$,
\[
\wt(\mathbf v_{a,b})=\begin{cases}\bigl(q-1-K(ab)\bigr)/4, & \text{if } ab\ne 0,\\ q/4, & \text{if } ab=0.\end{cases}
\]
\item The set of nonzero weights of $\cK_r$ is
\[
\{\wt(\mathbf v):\, \mathbf v\in\cK_r\setminus\{\mathbf 0\}\}=\bigl[2^{4r-2}-2^{2r-1},\,2^{4r-2}+2^{2r-1}-1\bigr]\cap\Z.
\]
\end{enumerate}
\end{lemma}

\begin{proof}
(1) Recall from Section~\ref{sec:weight} that the quaternary code $\cK_r=\cK(\Pi)$ is $\F_4$-linear, and from Section~\ref{sec:codes} that the binary code $\cC_0$ in \eqref{eq:C0} has dimension $2m$. 
The $\F_2$-linear map $(a,b)\mapsto(\Tr_{q/2}(ay+b/y))_{y\in\F_q^\times}$ maps the $2m$-dimensional space 
$\F_q^2$ onto $\cC_0$, and hence it is injective. Now suppose that $\mathbf v_{a,b}=\mathbf 0$. 
Then Lemma~\ref{lem:concat}(1) shows that $\Tr_{q/2}(ay+b/y)=0$ for all $y\in\F_q^\times$, 
and therefore $a=b=0$. Thus, the map $(a,b)\mapsto \mathbf v_{a,b}$ is injective and $\dim_{\F_4}(\cK_r)=\log_4(q^2)=4r$.

(2) We apply Lemma~\ref{lem:weight} with $D=\F_q^\times$, a single block and $\mathbf s=\mathbf 0$. 
By Lemma~\ref{lem:concat}(3), each triplet outside $Z(a,b)$ contributes $2$ to the weight of the codeword 
$(\Tr_{q/2}(ay+b/y))_{y\in\F_q^\times}$ of $\cC_0$, and each triplet in $Z(a,b)$ contributes $0$. 
Hence, this weight equals $2\wt(\mathbf v_{a,b})$ and \eqref{eq:weightK} gives
\[
2\wt(\mathbf v_{a,b})=\frac12\Bigl(q-1-\sum_{y\in\F_q^\times}\chi(ay+b/y)\Bigr).
\]
First let $ab\ne 0$. Replacing $y$ by $y/a$, we obtain $\sum_{y}\chi(ay+b/y)=\sum_{y}\chi(y+ab/y)=K(ab)$, and therefore $\wt(\mathbf v_{a,b})=(q-1-K(ab))/4$. Next let $b=0\ne a$. Then
\[
\sum_{y\in\F_q^\times}\chi(ay)=\sum_{x\in\F_q}\chi(x)-\chi(0)=-1,
\]
and hence $\wt(\mathbf v_{a,b})=q/4$. 
Finally, if $a=0\ne b$, replacing $y$ by $1/y$ reduces this case to the previous one, 
and again $\wt(\mathbf v_{a,b})=q/4$. 

(3) Applying Lemma~\ref{lem:LW} with $m=4r$, we know that the Kloosterman sums $K(u)$ with $u\in\F_q^\times$ 
take exactly the integer values congruent to $-1$ modulo $4$ in the interval $[-2^{2r+1}+1,\,2^{2r+1}+1]$. 
Since both endpoints are congruent to $1$ modulo $4$,  
then the largest and the smallest values of $K(u)$ are $2^{2r+1}-1$ and $-2^{2r+1}+3$, respectively. 
It follows from (2) that the largest value gives the minimum weight and the smallest value gives the maximum weight, 
and the corresponding weights are
\[
\frac{q-1-(2^{2r+1}-1)}4=2^{4r-2}-2^{2r-1}\ \text{and}\ \frac{q-1-(-2^{2r+1}+3)}4=2^{4r-2}+2^{2r-1}-1.
\]
 Since $K(u)$ takes every value congruent to $-1$ modulo $4$ between these two extremes, the weights $(q-1-K(u))/4$ take every integer value between the minimum and the maximum weight. The remaining nonzero codewords, namely those with $ab=0$, have weight $q/4$, which lies in this range.
\end{proof}

Recall that Corollary~\ref{cor:param}(1) determines the dimension of $\cC_D(V,\Phi)$ under the assumption that the map $(a,b)\mapsto(v_{a,b}(x_Q))_{Q\in D/\F_4^\times}$ is injective, which depends on $D$. With the help of Lemma~\ref{lem:Kr}, the next corollary replaces this assumption by the explicit condition that fewer than $2^{4r-2}-2^{2r-1}$ triplets of $\Pi$ lie outside $D$, where $2^{4r-2}-2^{2r-1}$ is the minimum distance of $\cK_r$ by Lemma~\ref{lem:Kr}(3). This condition holds for all codes $\cC_D(V,\Phi)$ in the rest of the paper, and hence their dimensions are all given by this corollary.

\begin{corollary}\label{cor:dim}
Let $I\subseteq\{0,1,\dots,N-1\}$ be nonempty, and let $P$ be a subset of $\bigcup_{i\in I}\cO_i$ 
that contains no $\cO_i$. Let 
\[
D=\bigcup_{i\in I}D_i\setminus\bigcup_{Q\in P}Q,
\]
with the blocks $D_i\cap D$ for $i\in I$. If $(N-|I|)L+|P|<2^{4r-2}-2^{2r-1}$, 
then $\cC_D(V,\Phi)$ has parameters $[3(L|I|-|P|)+\ell,\,8r+\dim(V)]_2$ 
for every label code $V\subseteq\F_2^I$ and every linear map $\Phi:V\to\F_2^\ell$.
\end{corollary}
\begin{proof}
Let $(a,b)\ne(0,0)$. By Lemma~\ref{lem:Kr}(1), the code $\cK_r$ has $4^{4r}=q^2$ codewords, and hence the map $(a,b)\mapsto \mathbf v_{a,b}$ from $\F_q^2$ onto $\cK_r$ is injective. 
Then $\mathbf v_{a,b}\ne\mathbf 0$, and $\mathbf v_{a,b}$ 
is nonzero at no fewer than $2^{4r-2}-2^{2r-1}$ triplets in $\Pi$ by Lemma~\ref{lem:Kr}(3). 
Since at most $(N-|I|)L+|P|$ triplets in $\Pi$ lie outside $D/\F_4^\times$, 
it follows that $\mathbf v_{a,b}$ is nonzero at some triplet in $D/\F_4^\times$. 
Therefore, the map $(a,b)\mapsto(v_{a,b}(x_Q))_{Q\in D/\F_4^\times}$ is injective. 
Note also that every block $D_i\cap D$ is nonempty, as $P$ contains no $\cO_i$. 
Hence, by Corollary~\ref{cor:param}(1), we have $\dim(\cC_D(V,\Phi))=2\cdot 4r+\dim(V)=8r+\dim(V)$. 
The length then follows from the fact $|D|=3(L|I|-|P|)$. 
This completes the proof. 
\end{proof}

The following lemma on binary digit sums is the arithmetic input for the congruence of the partial Kloosterman sums.

\begin{lemma}\label{lem:digit}
For every integer $e\equiv 0\pmod{3L}$ with $e\not\equiv 0\pmod{q-1}$ and every integer $j$, 
we have 
\[
\sdig(j)+\sdig(j+e)\ \ge\ 4. 
\]
\end{lemma}

\begin{proof}
Suppose, to the contrary, that $\sdig(j)+\sdig(j+e)\le 3$ for some integer $j$. 
Expanding the residues of $j$ and $j+e$ modulo $q-1$ in base $2$, 
we can write $e\equiv e'\pmod{q-1}$, where $e'$ 
is a sum of at most three terms of the form $\pm 2^{p}$ with $0\le p<m$. 
Since $3L\mid e$ and $3L\mid (q-1)$, the integer $e'$ is divisible both by $3$ and $L$. 
We show that these two conditions further force $e'\equiv 0\pmod{q-1}$, 
which contradicts the assumption $e\not\equiv 0\pmod{q-1}$.

We first reduce the powers of $2$ modulo $3$ and modulo $L$. 
Note that $2^{p}\equiv(-1)^{p}\pmod 3$ and $2^{2r}\equiv-1\pmod L$, where $L=2^{2r}+1$. 
Write $p=2r\lfloor p/(2r)\rfloor+\bar{p}$ with $0\le\bar{p}<2r$, and put $\delta_{p}=(-1)^{\lfloor p/(2r)\rfloor}$. Then $2^{p}\equiv\delta_{p}2^{\bar{p}}\pmod L$, where $\delta_{p}=1$ if $0\le p<2r$ and $\delta_{p}=-1$ if $2r\le p<4r$. Since $2r$ is even, we also have $(-1)^{p}=(-1)^{\bar{p}}$. We now distinguish the cases according to the number of terms of $e'$.

\begin{itemize}
\item Suppose that $e'$ has no terms. Then $e'=0$ and $e\equiv 0\pmod{q-1}$, a contradiction. 

\item Suppose that $e'$ has one term. Then $e'=\pm 2^{p}$ and $e'$ is not divisible by $3$, a contradiction. 

\item Suppose that $e'$ has two terms, written as $e'=\varepsilon_12^{p_1}+\varepsilon_22^{p_2}$ with $\varepsilon_1,\varepsilon_2\in\{1,-1\}$. Then $3$ divides $\varepsilon_1(-1)^{p_1}+\varepsilon_2(-1)^{p_2}$. 
Since a sum of two signs is divisible by $3$ only if it is zero, we get $\varepsilon_1(-1)^{p_1}=-\varepsilon_2(-1)^{p_2}$. 
On the other hand, $L$ divides the integer $\varepsilon_1\delta_{p_1}2^{\bar{p}_1}+\varepsilon_2\delta_{p_2}2^{\bar{p}_2}$, 
whose absolute value is at most $2^{2r}<L$. 
Hence, this integer is zero, which forces $\bar{p}_1=\bar{p}_2$ and $\varepsilon_1\delta_{p_1}=-\varepsilon_2\delta_{p_2}$. 
From $\bar{p}_1=\bar{p}_2$, we get $(-1)^{p_1}=(-1)^{p_2}$, and the two relations above give $\varepsilon_1=-\varepsilon_2$ 
and $\delta_{p_1}=\delta_{p_2}$. Therefore, $p_1=p_2$ and $e'=0$, a contradiction. 

\item Suppose that $e'$ has three terms, written as $e'=\varepsilon_12^{p_1}+\varepsilon_22^{p_2}+\varepsilon_32^{p_3}$ with $\varepsilon_1,\varepsilon_2,\varepsilon_3\in\{1,-1\}$. Then $3$ divides $\varepsilon_1(-1)^{p_1}+\varepsilon_2(-1)^{p_2}+\varepsilon_3(-1)^{p_3}$. 
Since a sum of three signs is divisible by $3$ only if it equals $\pm 3$, we get $\varepsilon_1(-1)^{p_1}=\varepsilon_2(-1)^{p_2}=\varepsilon_3(-1)^{p_3}$. 
Moreover, $L$ divides the integer $\Lambda=\varepsilon_1\delta_{p_1}2^{\bar{p}_1}+\varepsilon_2\delta_{p_2}2^{\bar{p}_2}+\varepsilon_3\delta_{p_3}2^{\bar{p}_3}$  
and $|\Lambda|\le 3\cdot 2^{2r-1}<2L$. It follows that $\Lambda\in\{0,L,-L\}$. 
We treat the cases $\Lambda=0$ and $\Lambda=\pm L$ separately.
\begin{itemize}
\item [$\ast$]  If $\Lambda=0$, then three signed powers of $2$ add up to zero. This happens only for sums of the form 
$\pm(2^{p}+2^{p}-2^{p+1})$. After reordering the terms, we may assume that $\bar{p}_1=\bar{p}_2$, 
$\bar{p}_3=\bar{p}_1+1$ and $\varepsilon_1\delta_{p_1}=\varepsilon_2\delta_{p_2}=-\varepsilon_3\delta_{p_3}$. 
Since $(-1)^{p_3}=-(-1)^{p_1}=-(-1)^{p_2}$, the equalities $\varepsilon_1(-1)^{p_1}=\varepsilon_2(-1)^{p_2}=\varepsilon_3(-1)^{p_3}$ give 
$\varepsilon_1=\varepsilon_2=-\varepsilon_3$. Together with the previous relation, 
this yields $\delta_{p_1}=\delta_{p_2}=\delta_{p_3}$. Therefore, $p_1=p_2$ and $p_3=p_1+1$, 
implying that $e'=\varepsilon_1(2^{p_1}+2^{p_1}-2^{p_1+1})=0$. This is a contradiction. 

\item [$\ast$]  If $\Lambda=\pm L=\pm(2^{2r}+1)$, then $\Lambda$ is odd. 
Since every term of $\Lambda$ with a positive exponent of $2$ is even, an odd number of $\bar{p}_1,\bar{p}_2,\bar{p}_3$ are zero. 
They are not all zero, since otherwise $|\Lambda|\le 3<L$. Hence, exactly one of them is zero, 
say $\bar{p}_3=0$. Let $\varepsilon\in\{1,-1\}$ be the sign of $\Lambda$. Then $\Lambda=\varepsilon(2^{2r}+1)$. 
Since the third term of $\Lambda$ is $\pm 1$, the sum of the first two terms is $\varepsilon 2^{2r}$ 
or $\varepsilon(2^{2r}+2)$. Each of the first two terms has absolute value at most $2^{2r-1}$. Hence, 
their sum is $\varepsilon 2^{2r}$, and the third term equals $\varepsilon$. 
This forces $\bar{p}_1=\bar{p}_2=2r-1$ and $\varepsilon_1\delta_{p_1}=\varepsilon_2\delta_{p_2}=\varepsilon_3\delta_{p_3}=\varepsilon$. 
Now $(-1)^{p_1}=(-1)^{p_2}=-1$ and $(-1)^{p_3}=1$. Since $\varepsilon_1(-1)^{p_1}=\varepsilon_2(-1)^{p_2}=\varepsilon_3(-1)^{p_3}$, 
we obtain $-\varepsilon\delta_{p_1}=-\varepsilon\delta_{p_2}=\varepsilon\delta_{p_3}$. Thus, $p_1=p_2$, 
while $p_3$ lies in the other half of $\{0,1,\dots,4r-1\}$. The first possibility is $p_1=p_2=2r-1$ and $p_3=2r$, 
which gives $e'=\varepsilon(2^{2r-1}+2^{2r-1}-2^{2r})=0$. The second possibility is $p_1=p_2=4r-1$ and $p_3=0$, 
which gives $e'=\varepsilon(1-2^{4r-1}-2^{4r-1})=\varepsilon(1-2^{4r})\equiv 0\pmod{q-1}$. Again, we have a contradiction. 
\end{itemize}
\end{itemize}
In summary, every case leads to a contradiction, and hence $\sdig(j)+\sdig(j+e)\ge 4$. 
\end{proof}

By \eqref{eq:kappaw}, the $N$ partial sums $\kappa_i(a,b)$ are congruent to $3L$ modulo $4$ for all $a,b\in\F_q$. The next theorem shows that they agree even modulo $16$.

\begin{theorem}\label{thm:congruence}
For all $a,b\in\F_q$ and $0\le i,i'<N$, we have 
\[
\kappa_i(a,b)\equiv\kappa_{i'}(a,b)\pmod{16}\ \text{and}\ w_i(a,b)\equiv\wt(\mathbf v_{a,b})\pmod 4.
\]
\end{theorem}

\begin{proof}
By \eqref{eq:kappaw}, we have $\kappa_i(a,b)-\kappa_{i'}(a,b)=-4\bigl(w_i(a,b)-w_{i'}(a,b)\bigr)$, 
and therefore the first congruence gives $w_i(a,b)\equiv w_{i'}(a,b)\pmod 4$ for all $i,i'$. Then
\[
\wt(\mathbf v_{a,b})=\sum_{i'=0}^{N-1}w_{i'}(a,b)\equiv Nw_i(a,b)\pmod 4
\]
for every $i$. Since $N=1+4+\dots+4^{r-1}\equiv 1\pmod 4$, this gives the second congruence. 
It remains to prove the first congruence. 
We do this in four steps. 

\emph{Step 1. Reduction to twisted Kloosterman sums.} Let $\mathfrak p$ and the Teichm\"uller character $\omega_{\mathfrak p}$ be as in Section~\ref{sec:prelim-sums}. Since $\omega_{\mathfrak p}$ is injective and $\alpha$ has order $q-1$, the value $\omega_{\mathfrak p}(\alpha)$ is a primitive $(q-1)$th root of unity. Put $\zeta_N=\omega_{\mathfrak p}(\alpha)^{3L}$. Since $3LN=q-1$, the number $\zeta_N$ is a primitive $N$th root of unity. For an integer $k$, let $\eta_k$ be the multiplicative character of $\F_q^\times$ with $\eta_k(\alpha^j)=\zeta_N^{jk}$. Then $\eta_k$ is trivial on $H=\langle\alpha^N\rangle$ and depends only on $k$ modulo $N$. Since $\eta_k$ takes the constant value $\zeta_N^{i'k}$ on the coset $D_{i'}=\alpha^{i'}H$, we have
\[
\sum_{i'=0}^{N-1}\kappa_{i'}(a,b)\zeta_N^{i'k}=\sum_{y\in\F_q^\times}\eta_k(y)\chi(ay+b/y)=K(\eta_k,a,b).
\]
Given a fixed $i$, multiplying this identity by $\zeta_N^{-ik}$ and summing over $k=0,1,\dots,N-1$, we obtain
\begin{equation}\label{eq:inversion}
N\kappa_i(a,b)=\sum_{k=0}^{N-1}K(\eta_k,a,b)\zeta_N^{-ik},
\end{equation}
as $\sum_{k=0}^{N-1}\zeta_N^{(i'-i)k}$ equals $N$ for $i'=i$ and $0$ otherwise. 
Since $\zeta_N^0=1$, the term with $k=0$ equals $K(\eta_0,a,b)$ and does not depend on $i$. 
For all $i$ and $i'$, we then obtain that 
\begin{equation}\label{eq:fourierdiff}
N\bigl(\kappa_i(a,b)-\kappa_{i'}(a,b)\bigr)=\sum_{k\ne 0}K(\eta_k,a,b)\bigl(\zeta_N^{-ik}-\zeta_N^{-i'k}\bigr).
\end{equation}
It therefore suffices to show that $K(\eta_k,a,b)\in 16\,\Z[\zeta_{q-1}]$ for every integer $k\not\equiv 0\pmod N$.

\emph{Step 2. Expansion by Gauss sums.} The character $\omega_{\mathfrak p}^{\,j}$ depends only on the integer $j$ modulo $q-1$, and $\eta_k=\omega_{\mathfrak p}^{e_k}$ with $e_k=3Lk$. In the sums below, the indices $j$ and $j'$ run over $0,1,\dots,q-2$. For every $u\in\F_q^\times$, we have
\[
\frac1{q-1}\sum_jG(\omega_{\mathfrak p}^{-j})\omega_{\mathfrak p}^{\,j}(u)=\frac1{q-1}\sum_{x\in\F_q^\times}\chi(x)\sum_j\omega_{\mathfrak p}^{\,j}(u/x)=\chi(u),
\]
since the inner sum $\sum_j\omega_{\mathfrak p}^{\,j}(u/x)$ equals $q-1$ for $x=u$ and $0$ otherwise. Thus, $\chi(u)$ is a linear combination of the values $\omega_{\mathfrak p}^{\,j}(u)$, with Gauss sums as coefficients. Now let $ab\ne 0$. Since $\chi(ay+b/y)=\chi(ay)\chi(b/y)$, we expand both factors in this way, multiply by $\omega_{\mathfrak p}^{e_k}(y)$ and sum over $y\in\F_q^\times$. By the orthogonality relation
\[
\sum_{y\in\F_q^\times}\omega_{\mathfrak p}^{e_k}(y)\omega_{\mathfrak p}^{\,j}(y)\omega_{\mathfrak p}^{-j'}(y)=\begin{cases}q-1, & \text{if } j'\equiv j+e_k\pmod{q-1},\\ 0, & \text{otherwise},\end{cases}
\]
only the terms with $j'\equiv j+e_k\pmod{q-1}$ remain. This gives
\begin{equation}\label{eq:mellin}
K(\eta_k,a,b)=\frac1{q-1}\sum_{j=0}^{q-2}G(\omega_{\mathfrak p}^{-j})\,G(\omega_{\mathfrak p}^{-j-e_k})\,\omega_{\mathfrak p}^{\,j}(a)\,\omega_{\mathfrak p}^{j+e_k}(b).
\end{equation}

\emph{Step 3. Valuation at $\mathfrak p$.} Let $k\not\equiv 0\pmod N$. Then $e_k=3Lk$ satisfies $e_k\equiv 0\pmod{3L}$ and $e_k\not\equiv 0\pmod{q-1}$, and Lemma~\ref{lem:digit} applies to $e=e_k$. We distinguish four cases.
\begin{itemize}
\item Let $ab\ne 0$. In \eqref{eq:mellin}, the factors $\omega_{\mathfrak p}^{\,j}(a)$ and $\omega_{\mathfrak p}^{j+e_k}(b)$ are roots of unity, and $1/(q-1)$ is a $\mathfrak p$-adic unit since $q-1$ is odd. By Lemma~\ref{lem:stickelberger}, the Gauss sums $G(\omega_{\mathfrak p}^{-j})$ and $G(\omega_{\mathfrak p}^{-j-e_k})$ have valuations $\sdig(j)$ and $\sdig(j+e_k)$. Hence, the $j$th term of \eqref{eq:mellin} has valuation $\sdig(j)+\sdig(j+e_k)$, which is at least $4$ by Lemma~\ref{lem:digit}. It follows that $v_{\mathfrak p}(K(\eta_k,a,b))\ge 4$.
\item Let $b=0\ne a$. Then the substitution $x=ay$ gives $K(\eta_k,a,0)=\omega_{\mathfrak p}^{-e_k}(a)G(\omega_{\mathfrak p}^{e_k})$, whose valuation is $\sdig(-e_k)\ge 4$ by Lemmas~\ref{lem:stickelberger} and~\ref{lem:digit} with $j=-e_k$.
\item Let $a=0\ne b$. Then the substitution $x=b/y$ gives $K(\eta_k,0,b)=\omega_{\mathfrak p}^{e_k}(b)G(\omega_{\mathfrak p}^{-e_k})$, whose valuation is $\sdig(e_k)\ge 4$ by Lemmas~\ref{lem:stickelberger} and~\ref{lem:digit} with $j=0$.
\item Let $a=b=0$. Then $K(\eta_k,0,0)=\sum_{y\in\F_q^\times}\eta_k(y)=0$, since $\eta_k$ is nontrivial.
\end{itemize}

\emph{Step 4. All primes above $2$.} Every prime ideal of $\Z[\zeta_{q-1}]$ containing $2$ has the form $\sigma(\mathfrak p)$ for an automorphism $\sigma$ of $\Q(\zeta_{q-1})$. Moreover, $v_{\sigma(\mathfrak p)}(x)=v_{\mathfrak p}(\sigma^{-1}(x))$ for all nonzero $x$. Since $k\not\equiv 0\pmod N$, the number $\zeta_N^k$ is an $N$th root of unity different from $1$, and the same holds for $\sigma^{-1}(\zeta_N^k)$. Hence, $\sigma^{-1}(\zeta_N^k)=\zeta_N^{k'}$ for an integer $k'\not\equiv 0\pmod N$. Since $\chi$ takes the values $\pm 1$ and $\sigma^{-1}(\eta_k(\alpha^j))=\sigma^{-1}(\zeta_N^k)^j=\eta_{k'}(\alpha^j)$ for every integer $j$, we have
\[
\sigma^{-1}\bigl(K(\eta_k,a,b)\bigr)=K(\eta_{k'},a,b).
\]
By Step~3, we deduce that 
\[
v_{\sigma(\mathfrak p)}\bigl(K(\eta_k,a,b)\bigr)=v_{\mathfrak p}\bigl(K(\eta_{k'},a,b)\bigr)\ge 4.
\]
Since $2$ is unramified in $\Q(\zeta_{q-1})$, the ideal $(2)$ is the product of these prime ideals with exponent one. 
Hence, $K(\eta_k,a,b)\in 16\,\Z[\zeta_{q-1}]$ for every $k\not\equiv 0\pmod N$. 
By \eqref{eq:fourierdiff}, the integer $N(\kappa_i(a,b)-\kappa_{i'}(a,b))$ lies in $16\,\Z[\zeta_{q-1}]\cap\Z=16\Z$. 
Since $N$ is odd, it follows that $\kappa_i(a,b)\equiv\kappa_{i'}(a,b)\pmod{16}$. 
\end{proof}

With \eqref{eq:weight}, the weight of $\mathbf c_D(a,b,\mathbf s)$ can also be expressed in terms of 
$\mathbf s$ and the numbers $w_i(a,b)$. 
Hence, the congruences in Theorem~\ref{thm:congruence} also restrict these weights when $D$ is a union of cosets of $H$ as follows.

\begin{corollary}\label{cor:mod8}
Let $I\subseteq\{0,1,\dots,N-1\}$ be nonempty and let $D=\bigcup_{i\in I}D_i$. For all $a,b\in\F_q$ and $\mathbf s\in\F_2^I$, the integer $\wt(\mathbf c_D(a,b,\mathbf s))-3\wt(\mathbf s)$ is divisible by
\[
\begin{cases}8, & \text{if } |I|-2\wt(\mathbf s)\equiv 0\pmod 4,\\ 4, & \text{if } |I|-2\wt(\mathbf s)\equiv 2\pmod 4,\\ 2, & \text{otherwise}.\end{cases}
\]
\end{corollary}

\begin{proof}
By \eqref{eq:weight}, we have $\wt(\mathbf c_D(a,b,\mathbf s))=3L\wt(\mathbf s)+2\sum_{i\in I}(-1)^{s_i}w_i(a,b)$. 
Since $L=4^r+1\equiv 1\pmod 8$ for each $r\geq 2$, we have $3L\wt(\mathbf s)\equiv 3\wt(\mathbf s)\pmod 8$. 
Using Theorem~\ref{thm:congruence}, we then have $w_i(a,b)\equiv\wt(\mathbf v_{a,b})\pmod 4$ for all $i\in I$. 
As a result, we obtain 
\[
2\sum_{i\in I}(-1)^{s_i}w_i(a,b)\equiv 2\bigl(|I|-2\wt(\mathbf s)\bigr)\wt(\mathbf v_{a,b})\pmod 8 .
\]
Then the right-hand side is divisible by $8$ if $|I|-2\wt(\mathbf s)\equiv 0\pmod 4$, by $4$ if $|I|-2\wt(\mathbf s)\equiv 2\pmod 4$, and by $2$ in every case.
\end{proof}

\subsection{\texorpdfstring{Lower bounds on the minimum distances}{Lower bounds on the minimum distances}}\label{sec:bounds}

The congruence in Theorem~\ref{thm:congruence} restricts the residues of the partial sums, 
and the Weil bound in Lemma~\ref{lem:weilbound} controls their sizes. 
Combining these two results, we naturally obtain lower bounds on the minimum distances of the codes $\cC_D(V,\Phi)$ for every $r\ge 2$. 
We first bound signed sums of the weights $w_i(a,b)$.

\begin{lemma}\label{lem:weil}
Let $I\subseteq\{0,1,\dots,N-1\}$ be nonempty and let $\mathbf s\in\F_2^I$. Then, for all $a,b\in\F_q$,
\begin{equation}\label{eq:weildev}
\Bigl|\sum_{i\in I}(-1)^{s_i}w_i(a,b)-\bigl(|I|-2\wt(\mathbf s)\bigr)\frac{\wt(\mathbf v_{a,b})}{N}\Bigr|\ \le\ \frac{4^r}{2N}\sqrt{(N-1)\bigl(N|I|-(|I|-2\wt(\mathbf s))^2\bigr)} .
\end{equation}
\end{lemma}

\begin{proof}
We keep the notation of Step~1 in the proof of Theorem~\ref{thm:congruence}, namely the primitive $N$th root of unity $\zeta_N=\omega_{\mathfrak p}(\alpha)^{3L}$ and the characters $\eta_k$ of $\F_q^\times$ with $\eta_k(\alpha^j)=\zeta_N^{jk}$. 
Multiplying \eqref{eq:inversion} by $(-1)^{s_i}$ 
and summing over $i\in I$, we obtain 
\[
\sum_{i\in I}(-1)^{s_i}\kappa_i(a,b)=\frac1N\sum_{k=0}^{N-1}K(\eta_k,a,b)\tau_k,
\]
where $\tau_k=\sum_{i\in I}(-1)^{s_i}\zeta_N^{-ik}$. For $k=0$, the character $\eta_0$ is trivial, 
implying that $K(\eta_0,a,b)=\sum_{i=0}^{N-1}\kappa_i(a,b)$, denoted by $\kappa$. 
Moreover, $\tau_0=|I|-2\wt(\mathbf s)$. 
Then summing \eqref{eq:kappaw} over $i=0,1,\dots,N-1$ gives rise to 
$\kappa=3LN-4\wt(\mathbf v_{a,b})$. 
After moving the term with $k=0$ to the left-hand side, we obtain
\begin{equation}\label{eq:signedfourier}
\sum_{i\in I}(-1)^{s_i}\Bigl(\kappa_i(a,b)-\frac{\kappa}{N}\Bigr)=\frac1N\sum_{k\ne 0}K(\eta_k,a,b)\tau_k.
\end{equation}

We now bound the right-hand side. Let $k\ne 0$. 
If $ab\ne 0$, then $|K(\eta_k,a,b)|\le 2\sqrt q=2\cdot 4^r$ by Lemma~\ref{lem:weilbound}. 
If $ab=0$, then $K(\eta_k,a,b)$ is $0$ or a root of unity times the Gauss sum of a nontrivial character, 
as computed in Step~3 of the proof of Theorem~\ref{thm:congruence}. 
Hence, its absolute value is at most $4^r$. 
In both cases, we arrive at $|K(\eta_k,a,b)|\le 2\cdot 4^r$. 
With the orthogonality of the $N$th roots of unity, we also obtain
\[
\sum_{k=0}^{N-1}|\tau_k|^2=\sum_{i,i'\in I}(-1)^{s_i+s_{i'}}\sum_{k=0}^{N-1}\zeta_N^{(i'-i)k}=N|I|.
\]
After removing the term $k=0$, we get $\sum_{k\ne 0}|\tau_k|^2=N|I|-(|I|-2\wt(\mathbf s))^2$. 
It then follows from the Cauchy--Schwarz inequality over the $N-1$ values $k\ne 0$ that
\[
\Bigl|\sum_{k\ne 0}K(\eta_k,a,b)\tau_k\Bigr|\le 2\cdot 4^r\sum_{k\ne 0}|\tau_k|\le 2\cdot 4^r\sqrt{(N-1)\bigl(N|I|-(|I|-2\wt(\mathbf s))^2\bigr)}.
\]
On the other hand, it follows from \eqref{eq:kappaw} that $\kappa_i(a,b)-\kappa/N=-4\bigl(w_i(a,b)-\wt(\mathbf v_{a,b})/N\bigr)$, 
yielding
\begin{equation}\label{eq:signedweight}
\sum_{i\in I}(-1)^{s_i}\Bigl(\kappa_i(a,b)-\frac{\kappa}{N}\Bigr)=-4\Bigl(\sum_{i\in I}(-1)^{s_i}w_i(a,b)-\bigl(|I|-2\wt(\mathbf s)\bigr)\frac{\wt(\mathbf v_{a,b})}{N}\Bigr).
\end{equation}
Comparing the two expressions \eqref{eq:signedfourier} and \eqref{eq:signedweight} for $\sum_{i\in I}(-1)^{s_i}(\kappa_i(a,b)-\kappa/N)$ and dividing by $4$ gives \eqref{eq:weildev}. 
\end{proof}

Next, we combine Lemma~\ref{lem:weil} with the range of the weights in Lemma~\ref{lem:Kr}(3). For a nonempty set $I\subseteq\{0,1,\dots,N-1\}$ and $\mathbf s\in\F_2^I$, we let
\[
B(\mathbf s)=\begin{cases}
2\bigl(2^{4r-2}-2^{2r-1}-(N-|I|)L\bigr), & \text{if } \mathbf s=\mathbf 0,\\[6pt]
\begin{aligned}[t]3L\wt(\mathbf s)+\min\Bigl\{0,\ &\frac{2(|I|-2\wt(\mathbf s))(2^{4r-2}-2^{2r-1})}{N}\\ &-\frac{4^r}{N}\sqrt{(N-1)\bigl(N|I|-(|I|-2\wt(\mathbf s))^2\bigr)}\Bigr\},\end{aligned} & \text{if } \mathbf s\ne\mathbf 0,\ 2\wt(\mathbf s)\le|I|,\\[22pt]
\begin{aligned}[t]3L\wt(\mathbf s)+{}&\frac{2(|I|-2\wt(\mathbf s))(2^{4r-2}+2^{2r-1}-1)}{N}\\ &-\frac{4^r}{N}\sqrt{(N-1)\bigl(N|I|-(|I|-2\wt(\mathbf s))^2\bigr)},\end{aligned} & \text{if } 2\wt(\mathbf s)>|I|,
\end{cases}
\]
and we let $\beta(\mathbf s)$ be the smallest integer $x\ge B(\mathbf s)$ such that $x-3\wt(\mathbf s)$ 
is divisible by the power of $2$ given in Corollary~\ref{cor:mod8}. 
The next theorem gives a lower bound on the minimum distance of the codes in Corollary~\ref{cor:dim}.

\begin{theorem}\label{thm:general}
Let $I$, $P$ and $D$ be as in Corollary~\ref{cor:dim} with $(N-|I|)L+|P|<2^{4r-2}-2^{2r-1}$. 
Let $V\subseteq\F_2^I$ be a label code and let $\Phi:V\to\F_2^\ell$ be a linear map. 
Then $\cC_D(V,\Phi)$ has parameters $[3(L|I|-|P|)+\ell,\,8r+\dim(V),\,\ge d]_2$, where
\[
d=\min\Bigl\{\,\beta(\mathbf 0)-2|P|,\ \min\bigl\{\beta(\mathbf s)-3|P|+\wt(\Phi(\mathbf s)):\, \mathbf s\in V\setminus\{\mathbf 0\}\bigr\}\Bigr\}.
\]
\end{theorem}

\begin{proof}
The length and the dimension are given by Corollary~\ref{cor:dim}.
Let $D_I=\bigcup_{i\in I}D_i$. Then $D$ is obtained from $D_I$ by removing the triplets in $P$.
Let $\mathbf s\in V$ and $a,b\in\F_q$ with $(a,b,\mathbf s)\ne(0,0,\mathbf 0)$. 
We first show that $\wt(\mathbf c_{D_I}(a,b,\mathbf s))\ge B(\mathbf s)$.

For $\mathbf s=\mathbf 0$, we have $(a,b)\ne(0,0)$. By Lemma~\ref{lem:Kr}(1), $\cK_r$ has $4^{4r}=q^2$ codewords 
and the map $(a,b)\mapsto \mathbf v_{a,b}$ from $\F_q^2$ onto $\cK_r$ is injective. 
Then $\mathbf v_{a,b}\ne\mathbf 0$ and $\wt(\mathbf v_{a,b})\ge 2^{4r-2}-2^{2r-1}$ follows from Lemma~\ref{lem:Kr}(3).
Since each of the $N-|I|$ sets $\cO_i$ with $i\notin I$ has $L$ elements, we obtain $w_i(a,b)\le L$.
With \eqref{eq:weight}, we then have
\[
\wt\bigl(\mathbf c_{D_I}(a,b,\mathbf 0)\bigr)=2\sum_{i\in I}w_i(a,b)=2\Bigl(\wt(\mathbf v_{a,b})-\sum_{i\notin I}w_i(a,b)\Bigr)\ \ge\ B(\mathbf 0).
\]

For $\mathbf s\ne\mathbf 0$, we have the following two cases, and in both cases we prove that 
$\wt(\mathbf c_{D_I}(a,b,\mathbf s))\ge B(\mathbf s)$.
\begin{itemize}
    \item When $(a,b)\ne(0,0)$, it follows from \eqref{eq:weight} and \eqref{eq:weildev} that
\[
\begin{aligned}\wt(\mathbf c_{D_I}(a,b,\mathbf s))&=3L\wt(\mathbf s)+2\sum_{i\in I}(-1)^{s_i}w_i(a,b)\\ &\ge 3L\wt(\mathbf s)+\frac{2(|I|-2\wt(\mathbf s))\wt(\mathbf v_{a,b})}{N}\\ &\hphantom{{}\ge 3L\wt(\mathbf s)}-\frac{4^r}{N}\sqrt{(N-1)\bigl(N|I|-(|I|-2\wt(\mathbf s))^2\bigr)}.\end{aligned}
\]
Since the right-hand side is linear in $\wt(\mathbf v_{a,b})$ and $2^{4r-2}-2^{2r-1}\le\wt(\mathbf v_{a,b})\le 2^{4r-2}+2^{2r-1}-1$ by Lemma~\ref{lem:Kr}(3), 
we conclude that it is smallest at the lower end if $2\wt(\mathbf s)\le|I|$ and at the upper end if $2\wt(\mathbf s)>|I|$. 
With the definition of $B(\mathbf s)$, we then obtain $\wt(\mathbf c_{D_I}(a,b,\mathbf s))\ge B(\mathbf s)$.

\item When $(a,b)=(0,0)$, the codeword $\mathbf c_{D_I}(0,0,\mathbf s)$ clearly has weight $3L\wt(\mathbf s)$.
If $2\wt(\mathbf s)\le|I|$, then the minimum with $0$ in the definition of $B(\mathbf s)$ gives $B(\mathbf s)\le 3L\wt(\mathbf s)$.
If $2\wt(\mathbf s)>|I|$, then $|I|-2\wt(\mathbf s)<0$, and hence $B(\mathbf s)<3L\wt(\mathbf s)$. 
In both cases, we obtain $\wt(\mathbf c_{D_I}(0,0,\mathbf s))\ge B(\mathbf s)$. 
\end{itemize}

Since $\wt(\mathbf c_{D_I}(a,b,\mathbf s))-3\wt(\mathbf s)$ is divisible by the power of $2$ given in Corollary~\ref{cor:mod8}, it follows that $\wt(\mathbf c_{D_I}(a,b,\mathbf s))\ge\beta(\mathbf s)$.
Applying Lemma~\ref{lem:deletion} to each block, we see that removing a triplet lowers this weight further by at most $2$
if the triplet lies in a block $D_i$ with $s_i=0$, and by at most $3$ otherwise.
Hence, $\wt(\mathbf c_D(a,b,\mathbf s))$ is at least $\beta(\mathbf 0)-2|P|$ if $\mathbf s=\mathbf 0$ and at least $\beta(\mathbf s)-3|P|$ if $\mathbf s\ne\mathbf 0$.
Since $\Phi(\mathbf 0)=\mathbf 0$, adding $\wt(\Phi(\mathbf s))$ shows that $\wt(\mathbf c_D(a,b,\mathbf s)\,\|\,\Phi(\mathbf s))\ge d$. 
This completes the proof. 
\end{proof}

\section{\texorpdfstring{Two explicit families of binary codes with $38$ record-breaking codes from the case $r=2$}{Two explicit families of binary codes with 38 record-breaking codes from the case r=2}}\label{sec:r2}

In this section, we present two explicit families of binary codes $\cC_D(V,\Phi)$ with closed-form and tight lower bounds on their minimum distances 
from the case $r=2$, which can give $38$ record-breaking codes compared to Grassl's code table \cite{Grassl2026}. 
In this setting, it can be directly checked that  $q=256$, $L=17$, $N=5$, the subgroup $H=\langle\alpha^5\rangle$ has order $51$, and $|\Pi|=85$.

\subsection{\texorpdfstring{Weight vectors and zeros of the functions $v_{a,b}$}{Weight vectors and zeros of the functions v\_\{a,b\}}}\label{sec:split}

Recall that, for $a,b\in\F_{256}$, the codeword $\mathbf v_{a,b}\in \cK_2$ in \eqref{eq:Kr} has the weight vector 
$\mathbf w(a,b)=(w_0(a,b),\dots,w_4(a,b))$ with respect to the five blocks $D_0,\dots,D_4$. 
By Lemma~\ref{lem:weight}, the weights of the codewords of $\cC_D(V,\Phi)$ depend on all entries of $\mathbf w(a,b)$, 
and not only on their sum $\wt(\mathbf v_{a,b})$. Since $\kappa_i(a,b)=51-4w_i(a,b)$ by \eqref{eq:kappaw}, 
the weight vectors also give the joint distribution of the five partial Kloosterman sums $\kappa_0(a,b),\dots,\kappa_4(a,b)$. 
We therefore determine the weight vectors themselves, and the following two symmetries are useful.
\begin{itemize}
\item We have $v_{a,b}(\alpha x)=\Tr_{q/4}\bigl(a\alpha x+b^2\alpha^{-2}x^{-2}\bigr)=v_{a\alpha,b\alpha^{-1}}(x)$. Hence, $v_{a\alpha,b\alpha^{-1}}$ vanishes at $x$ exactly when $v_{a,b}$ vanishes at $\alpha x$. Since $x\mapsto\alpha x$ maps $\cO_i$ onto $\cO_{i+1}$ by \eqref{eq:orbits}, it follows that $w_i(a\alpha,b\alpha^{-1})=w_{i+1}(a,b)$.
\item We have $v_{a,b}(x^2)=\Tr_{q/4}\bigl(ax^2+b^2x^{-4}\bigr)=\Tr_{q/4}\bigl((a^{1/2}x+bx^{-2})^2\bigr)=v_{a^{1/2},b^{1/2}}(x)^2$.  
Hence, $v_{a^{1/2},b^{1/2}}$ vanishes at $x$ exactly when $v_{a,b}$ vanishes at $x^2$. Since $x\mapsto x^2$ maps $\cO_i$ onto $\cO_{2i}$, it follows that $w_i(a^{1/2},b^{1/2})=w_{2i}(a,b)$.
\end{itemize}
Since $2$ generates $(\Z/5\Z)^\times$, the maps $i\mapsto i+1$ and $i\mapsto 2i$ generate the group 
\[
\Gamma=\{i\mapsto ci+e:\, c\in(\Z/5\Z)^\times,\ e\in\Z/5\Z\}
\]
of order $20$ acting on the indices. 
It acts transitively on the ordered pairs of distinct indices. 
By the two symmetries above, the multiset of the weight vectors of the nonzero codewords of $\cK_2$ is invariant under $\Gamma$.
For each orbit under $\Gamma$ of the weight vectors of the nonzero codewords of $\cK_2$, Table~\ref{tab:split} lists a representative, the weight $\sum_{i=0}^{4}w_i$ of the corresponding codewords, and the number of nonzero codewords whose weight vector lies in the orbit.

\begin{theorem}\label{thm:split}
The nonzero codewords of $\cK_2$ have exactly $103$ distinct weight vectors $(w_0,\dots,w_4)$, which form the $17$ orbits under $\Gamma$ listed in Table~\ref{tab:split}.
\end{theorem}

\begin{table}[htbp]
\centering
\caption{Weight vectors of $\cK_2$}
\label{tab:split}
\begin{tabular}{@{}ccr@{\hspace{3em}}ccr@{}}
\toprule
 weight & representative & codewords & weight & representative & codewords\\
\midrule
56 & $(8,12,12,12,12)$ & 1275 & 63 & $(11,11,11,15,15)$ & 4080\\
57 & $(9,9,13,13,13)$ & 2040 & 64 & $(12,12,12,12,16)$ & 4590\\
58 & $(10,10,10,14,14)$ & 5100 & 65 & $(13,13,13,13,13)$ & 8160\\
59 & $(11,11,11,11,15)$ & 4080 & 66 & $(10,14,14,14,14)$ & 4080\\
60 & $(12,12,12,12,12)$ & 4080 & 67 & $(11,11,15,15,15)$ & 6120\\
61 & $(9,13,13,13,13)$ & 4080 & 68 & $(12,12,12,16,16)$ & 4590\\
62 & $(6,14,14,14,14)$ & 1020 & 69 & $(13,13,13,13,17)$ & 2040\\
62 & $(10,10,14,14,14)$ & 4080 & 70 & $(14,14,14,14,14)$ & 4080\\
 & & & 71 & $(11,15,15,15,15)$ & 2040\\
\bottomrule
\end{tabular}
\end{table}

\begin{proof}
For each of the $4^8-1$ nonzero pairs $(a,b)\in\F_{256}^2$, we compute the values $v_{a,b}(x_Q)$ with $Q\in\Pi$ 
and count the nonzero values on each of the five sets $\cO_0,\dots,\cO_4$. This gives $103$ distinct weight vectors. Since the multiset of the weight vectors is invariant under $\Gamma$, the set of these $103$ vectors is a union of orbits under $\Gamma$, namely of the $17$ orbits listed in Table~\ref{tab:split}.
\end{proof}

From now on, we fix the set
\[
D=D_0\cup D_1\cup D_2\cup D_3
\]
of size $204$, and we write $\mathbf s=(s_0,s_1,s_2,s_3)\in\F_2^4$. Since the codeword $\mathbf c_D(0,0,\mathbf s)=\hat{\mathbf s}$ has weight $51\wt(\mathbf s)$, 
which is only $51$ for $\wt(\mathbf s)=1$, 
a label vector of weight one would require many auxiliary coordinates to raise this weight. We therefore choose label codes without vectors of weight one for obtaining larger minimum distances of $\cC_D(V,\Phi)$. 
More precisely, the label codes that we use are subspaces of the $[4,3,2]_2$ even-weight code $\cE_4=\{\mathbf s\in\F_2^4:\, \wt(\mathbf s)\ \text{even}\}$ presented in Example~\ref{ex:blocks}, and hence only the cosets labeled by the vectors of $\cE_4$ are needed. The next corollary reads off from Table~\ref{tab:split} the minimum distance of $\cC_D(\{\mathbf 0\})$ and the minimum weights of these cosets.

\begin{corollary}\label{cor:cosets}
The code $\cC_D(\{\mathbf 0\})$ has parameters $[204,16,88]_2$. Moreover, for every nonzero $\mathbf s\in\cE_4$, 
we have 
\[
\mu_D(\mathbf s)=\begin{cases}86, & \text{if } \wt(\mathbf s)=2,\\ 84, & \text{if } \mathbf s=(1,1,1,1).\end{cases}
\]
\end{corollary}

\begin{proof}
The length and the dimension are given by Corollary~\ref{cor:dim}. By \eqref{eq:weight}, we have
\[
\wt(\mathbf c_D(a,b,\mathbf s))=51\wt(\mathbf s)+2\sum_{i:\,s_i=0}w_i(a,b)-2\sum_{i:\,s_i=1}w_i(a,b),
\]
where $i$ runs over $\{0,1,2,3\}$. The codeword with $a=b=0$ has weight $51\wt(\mathbf s)$. 
For $(a,b)\ne(0,0)$, we use Table~\ref{tab:split} to verify the following facts.
\begin{itemize}
\item For $\mathbf s=\mathbf 0$, the weight is $2\sum_{i=0}^{3}w_i(a,b)$. By Table~\ref{tab:split}, the sum of the four smallest entries of every weight vector is at least $44$, which implies that $\sum_{i=0}^{3}w_i(a,b)\ge 44$. Equality holds for the weight vector $(8,12,12,12,12)$, and hence the minimum distance is $88$.
\item For $\wt(\mathbf s)=2$, let $s_{i_1}=s_{i_2}=1$, and let $i_3,i_4$ be the other two indices in $\{0,1,2,3\}$. The weight equals $102-2\bigl(w_{i_1}+w_{i_2}-w_{i_3}-w_{i_4}\bigr)$. Every weight vector in Table~\ref{tab:split} takes at most two values. These values differ by $4$, except for $(6,14,14,14,14)$, whose smaller value occurs only once. Hence, $w_{i_1}+w_{i_2}-w_{i_3}-w_{i_4}\le 8$, and the weight is at least $86$. Since $\Gamma$ acts transitively on the ordered pairs of distinct indices, the orbit of $(12,12,12,16,16)$ contains a weight vector whose two entries $16$ lie at $i_1$ and $i_2$. Equality holds for this weight vector, and hence $\mu_D(\mathbf s)=86$.
\item For $\mathbf s=(1,1,1,1)$, the weight is $204-2\sum_{i=0}^{3}w_i(a,b)$. By Table~\ref{tab:split}, the sum of the four largest entries of every weight vector is at most $60$, which implies that $\sum_{i=0}^{3}w_i(a,b)\le 60$. Equality holds for the weight vector $(15,15,15,15,11)$, and hence $\mu_D(\mathbf s)=84$.
\end{itemize}
This completes the proof. 
\end{proof}

By Corollary~\ref{cor:cosets}, every nonzero vector of $\cE_4$ labels a coset of minimum weight $84$ or $86$, close to the minimum distance $88$ of $\cC_D(\{\mathbf 0\})$. 
Every $3$-dimensional subspace of $\F_2^4$ is the set of vectors $\mathbf s$ with $\sum_{i=0}^{3}u_is_i=0$ for some nonzero $\mathbf u\in\F_2^4$, and it contains the vector of weight one with support $\{i\}$ if $u_i=0$. Hence, $\cE_4$, which corresponds to $\mathbf u=(1,1,1,1)$, is the only $3$-dimensional label code without vectors of weight one. For dimension $18$, we take a subspace of $\cE_4$ whose three nonzero vectors have weight two, which avoids the smaller value $84$ of $\mu_D(\mathbf s)$ for $\mathbf s=(1,1,1,1)$ in Corollary~\ref{cor:cosets}, and we choose the one with $s_3=0$ to match the removal of triplets in $\cO_3$ from $D$ below.
We use $V=\cE_4$ and its subspace 
\[
\{\mathbf s\in\cE_4:\, s_3=0\}=\{(0,0,0,0),(1,1,0,0),(1,0,1,0),(0,1,1,0)\},
\]
which respectively give codes of dimensions $19$ and $18$ by Corollary~\ref{cor:dim}. 

Note also that every code $\cC_D(V,\Phi)$ contains $\cC_D(\{\mathbf 0\})$ with zeros appended  
and has minimum distance at most $88$, while the lower bounds on $d(n,16)$ and $d(n,17)$ in \cite{Grassl2026} 
are at least $90$ and $88$ for $204\le n\le 256$. 
In contrast, the lower bounds on $d(n,18)$ for $204\le n\le 209$ and on $d(n,19)$ for $204\le n\le 216$ in \cite{Grassl2026} are at most $87$. 
This is also why we just consider the families of binary codes $\cC_D(V,\Phi)$ with dimensions $18$ and $19$ in this section. 
To obtain shorter codes, we also remove triplets in $\cO_3$ from $D$.
In the following, we analyze how this removal changes the weights of the codewords. To this end, we distinguish four cases of $\mathbf s\in\cE_4$, namely 
$\mathbf s=\mathbf 0$; 
the three vectors $(1,1,0,0)$, $(1,0,1,0)$ and $(0,1,1,0)$ of weight two with $s_3=0$; 
the three vectors $(1,0,0,1)$, $(0,1,0,1)$ and $(0,0,1,1)$ of weight two with $s_3=1$; and 
$\mathbf s=(1,1,1,1)$. 

For $a,b\in\F_{256}$, we write $\cZ=Z(a,b)\cap\cO_3$ for the zero set of $v_{a,b}$ on $\cO_3$. 
By Lemma~\ref{lem:deletion}, removing a set $P\subseteq\cO_3$ of $t$ triplets from $D$ lowers the weight of $\mathbf c_D(a,b,\mathbf s)$ 
by at most $2t$ if $s_3=0$, and by $t+2|P\cap\cZ|$ if $s_3=1$. 
For the two cases with $s_3=0$, this bound does not depend on $\cZ$. 
For the two cases with $s_3=1$, the loss depends on the number $|P\cap\cZ|$ of zeros of $v_{a,b}$ in $P$. 
We therefore bound $|F\cap\cZ|$ in these two cases for sets $F\subseteq\cO_3$ that contain $P$.

To describe the sets $F$, we fix the primitive polynomial $X^8+X^4+X^3+X^2+1$ of $\F_{256}$ over $\F_2$ with root $\alpha$, and we identify the triplet $\alpha^{3+5\nu}\F_4^\times$ in $\cO_3$ with its index $\nu$ for $0\le\nu\le 16$. We consider three kinds of sets $F$, namely $\cO_3$ itself, the zero sets $Z(\gamma,0)\cap\cO_3$ with $\gamma\in\F_{256}^\times$, and the pairs $\{\nu,\nu'\}$ with $\nu-\nu'\equiv\pm1,\pm4,\pm6$ or $\pm7\pmod{17}$. The three parts of the next lemma bound $|F\cap\cZ|$ for these three kinds of sets in turn.

\begin{lemma}\label{lem:profile}
Let $(a,b)\ne(0,0)$, let $\mathbf s\in\cE_4$ with $s_3=1$, and let $f=\wt(\mathbf c_D(a,b,\mathbf s))$. The following statements hold.
\begin{enumerate}[label=(\arabic*)]
\item The number of zeros of $v_{a,b}$ on $\cO_3$ satisfies
\[
|\cZ|\le\begin{cases}4+(f-86)/2, & \text{if } \wt(\mathbf s)=2,\\ 2+(f-84)/2, & \text{if } \mathbf s=(1,1,1,1).\end{cases}
\]
\item If $\wt(\mathbf s)=2$ and $f=86$, then $|\cZ\cap Z(\gamma,0)|\le 3$ for every $\gamma\in\F_{256}^\times$.
\item If $\mathbf s=(1,1,1,1)$ and $f=84$, then $|F\cap\cZ|\le 1$ for every $F=\{\nu,\nu'\}\subseteq\cO_3$ with $\nu-\nu'\equiv\pm1,\pm4,\pm6$ or $\pm7\pmod{17}$.
\end{enumerate}
\end{lemma}

\begin{proof}
(1) By \eqref{eq:weight}, the weight $f$ and the number $|\cZ|=17-w_3(a,b)$ depend only on $\mathbf s$ and on the weight vector of $\mathbf v_{a,b}$. Evaluating them for the $103$ weight vectors in Theorem~\ref{thm:split} gives Table~\ref{tab:profile}, which lists, for the two cases with $s_3=1$ and each weight $f$ that occurs, the largest number $|\cZ|$ of zeros of $v_{a,b}$ on $\cO_3$. The bounds can be read off from Table~\ref{tab:profile}.

\begin{table}[ht]
\centering
\caption{Largest numbers of zeros of $v_{a,b}$ on $\cO_3$}
\label{tab:profile}
\small
\begin{tabular}{@{}llccccc@{}}
\toprule
$\mathbf s$ & quantity & \multicolumn{5}{c}{values}\\
\midrule
$(1,0,0,1)$, $(0,1,0,1)$, or $(0,0,1,1)$ & weight $f$ & 86 & 94 & 102 & 110 & 118\\
 & largest $|\cZ|$ & 4 & 7 & 8 & 9 & 11\\
\midrule
$(1,1,1,1)$ & weight $f$ & 84 & 92 & 100 & 108 & 116\\
 & largest $|\cZ|$ & 2 & 6 & 7 & 11 & 9\\
\bottomrule
\end{tabular}
\end{table}

(2) We directly verify this statement for all codewords $\mathbf c_D(a,b,\mathbf s)$ of weight $86$ with $\mathbf s$ of weight two and $s_3=1$, and for all $\gamma\in\F_{256}^\times$.

(3) Since $f=204-2\sum_{i=0}^{3}w_i(a,b)$, it follows from Table~\ref{tab:split} that $f=84$ if and only if $\mathbf v_{a,b}$ is one of the $408$ codewords of $\cK_2$ with weight vector $(15,15,15,15,11)$  
and $v_{a,b}$ then has two zeros on $\cO_3$. 
It can be further checked that the two zeros $\nu,\nu'$ of $v_{a,b}$ satisfy $\nu-\nu'\equiv\pm2,\pm3,\pm5$ or $\pm8\pmod{17}$ for all $408$ of these codewords. 
The residues $\pm1,\pm4,\pm6,\pm7$ and $\pm2,\pm3,\pm5,\pm8$ are disjoint and together form the $16$ nonzero residues modulo $17$. 
Hence, $\cZ\ne F$. Since $|\cZ|=|F|=2$, it then yields that $|F\cap\cZ|\le 1$.
\end{proof}

\subsection{\texorpdfstring{Two explicit families of binary codes of dimensions $18$ and $19$}{Two explicit families of binary codes of dimensions 18 and 19}}\label{sec:F256}

In this subsection, we explicitly describe the families of binary codes of dimensions $18$ and $19$ 
and bound their minimum distances. We order the triplets $Q=\alpha^j\F_4^\times$ with $0\le j<85$ such that they are ordered inside each block by increasing $j$.
For $P\subseteq\cO_3$, let
\[
D_P=D\setminus\bigcup_{Q\in P}Q,
\]
with the blocks $D_0,D_1,D_2$ and $D_3\cap D_P$. If $|P|\le 16$, then $17+|P|\le 33<56=2^{6}-2^{3}$. 
It follows from Corollary~\ref{cor:dim} that $\cC_{D_P}(V,\Phi)$ has parameters $[3(68-|P|)+\ell,\,16+\dim(V)]_2$ 
for every label code $V\subseteq\F_2^4$ and every linear map $\Phi:V\to\F_2^\ell$.

Next, we fix the label codes $V$ and the maps $\Phi$. The auxiliary coordinates used below are copies of coordinates of $\mathbf s$.
\begin{itemize}
\item For dimension $18$, we use the label code $V_2=\{\mathbf s\in\cE_4:\, s_3=0\}$ with the basis $(1,1,0,0)$ and $(1,0,1,0)$. 
Since $s_3=0$ for every $\mathbf s\in V_2$, it follows from Lemma~\ref{lem:deletion}(1) that removing a triplet in $\cO_3$ from $D$ 
lowers the weights of the codewords $\mathbf c_D(a,b,\mathbf s)$ with $\mathbf s\in V_2$ by at most $2$. 
For $\ell\ge 0$, let $\Phi_\ell:V_2\to\F_2^\ell$ be the map
\[
\Phi_\ell(\mathbf s)=(\underbrace{s_1,s_2,s_0,s_1,s_2,s_0,\dots}_{\ell})
\]
that takes the first $\ell$ terms of the periodic sequence $s_1,s_2,s_0,s_1,s_2,s_0,\dots$.
\item For dimension $19$, we use the label code $V_3=\cE_4$ with the basis $(1,1,0,0)$, $(1,0,1,0)$, and $(1,0,0,1)$. 
For $g,h\ge 0$, let $\Phi_{g,h}:V_3\to\F_2^{g+h}$ be the map
\[
\Phi_{g,h}(\mathbf s)=(\underbrace{s_3,\dots,s_3}_{g},\underbrace{s_1,s_2,s_3,s_0,s_1,\dots}_{h})
\]
that takes $g$ copies of $s_3$, followed by the first $h$ terms of the periodic sequence $s_1,s_2,s_3,s_0,s_1,\dots$. 
The purpose of the $g$ copies of $s_3$ is to raise the weights in the cosets with $s_3=1$, which lose more when triplets in $\cO_3$ are removed. 
For example, $\Phi_{0,4}(\mathbf s)=(s_1,s_2,s_3,s_0)$ is the map considered in Example~\ref{ex:blocks}.
\end{itemize}
These choices give the two families of binary codes
\[
\cC_{D_P}(V_2,\Phi_\ell)\ \text{and}\ \cC_{D_P}(V_3,\Phi_{g,h})
\]
of dimensions $18$ and $19$, respectively, where $P\subseteq\cO_3$ with $|P|\le 16$ and $\ell,g,h\ge 0$.
The next lemma gives the smallest weights of $\Phi_\ell(\mathbf s)$ and $\Phi_{g,h}(\mathbf s)$ in each case of nonzero $\mathbf s$.

\begin{lemma}\label{lem:tails}
The following statements hold.
\begin{enumerate}[label=(\arabic*)]
\item For every $\ell\ge 0$, we have 
$
\min\{\wt(\Phi_\ell(\mathbf s)):\, \mathbf s\in V_2\setminus\{\mathbf 0\}\}=\lfloor 2\ell/3\rfloor.
$

\item For every $g,h\ge 0$, put $h'=\lfloor h/4\rfloor+\lfloor (h+1)/4\rfloor$. Then, for every nonzero $\mathbf s\in V_3$, we have 
\[
\wt(\Phi_{g,h}(\mathbf s))\ge\begin{cases}\lfloor h/2\rfloor, & \text{if } \wt(\mathbf s)=2,\ s_3=0,\\ g+h', & \text{if } \wt(\mathbf s)=2,\ s_3=1,\\ g+h, & \text{if } \mathbf s=(1,1,1,1).\end{cases}
\]
Moreover, equality holds for some $\mathbf s$ in each of the three cases.
\end{enumerate}
\end{lemma}

\begin{proof}
(1) Note that any nonzero $\mathbf s\in V_2$ has weight two and $s_3=0$. 
Hence, $s_1+s_2+s_0=2$ and each of the $\lfloor\ell/3\rfloor$ full periods contributes $2$. 
The remaining terms are $s_1$ if $\ell\equiv 1\pmod 3$ and $s_1,s_2$ if $\ell\equiv 2\pmod 3$. We have $\min\{s_1:\, \mathbf s\in V_2\setminus\{\mathbf 0\}\}=0$, attained by $(1,0,1,0)$, and $\min\{s_1+s_2:\, \mathbf s\in V_2\setminus\{\mathbf 0\}\}=1$. Hence, $\min\{\wt(\Phi_\ell(\mathbf s)):\, \mathbf s\in V_2\setminus\{\mathbf 0\}\}$ is $2\lfloor\ell/3\rfloor$ if $\ell\not\equiv 2\pmod 3$ and $2\lfloor\ell/3\rfloor+1$ if $\ell\equiv 2\pmod 3$, which is $\lfloor 2\ell/3\rfloor$ in both cases.

(2) The $g$ copies of $s_3$ contribute $gs_3$ and each of the $\lfloor h/4\rfloor$ full periods $s_1,s_2,s_3,s_0$ contributes $\wt(\mathbf s)$. 
The remaining terms contribute $0$, $s_1$, $s_1+s_2$, and $s_1+s_2+s_3$ for $h\equiv 0,1,2,3\pmod 4$, respectively. 
We have three cases. 
\begin{itemize}
    \item If $s_3=0$, then $\wt(\mathbf s)=2$, and over the three such vectors the minimum of the contribution of the remaining terms is $0,0,1,1$ for $h\equiv 0,1,2,3\pmod 4$. 
It is attained by $(1,0,1,0)$ in all four cases. 
This gives $2\lfloor h/4\rfloor$ if $h\equiv 0,1\pmod 4$ and $2\lfloor h/4\rfloor+1$ if $h\equiv 2,3\pmod 4$, 
which is $\lfloor h/2\rfloor$ in both cases. 

    \item If $s_3=1$ and $\mathbf s$ has weight two, the minimum is $0,0,0,1$, attained by $(1,0,0,1)$. 
This gives $g+2\lfloor h/4\rfloor$ if $h\not\equiv 3\pmod 4$ and $g+2\lfloor h/4\rfloor+1$ if $h\equiv 3\pmod 4$, which is $g+h'$ in both cases.

    \item For $\mathbf s=(1,1,1,1)$, the desired result directly holds by noting that all $g+h$ terms equal $1$.
\end{itemize}
This completes the proof. 
 \end{proof}

We now provide closed-form bounds for the minimum distances of the codes $\cC_{D_P}(V_2,\Phi_\ell)$ and $\cC_{D_P}(V_3,\Phi_{g,h})$ and show that they are tight in the sense 
that exact cases can be identified such that the bounds is achieved. 
Note also that removing a triplet in $\cO_3$ from $D$ deletes three coordinates, 
and for a general binary code, puncturing three coordinates lowers the minimum distance by at most three \cite{MS1977}. 
However, our lower bounds presented in Theorems~\ref{thm:k18} and~\ref{thm:k19} can be considerably larger than the general bound.

\begin{theorem}\label{thm:k18}
Let $P\subseteq\cO_3$ with $|P|=t\le 16$ and let $\ell\ge 0$. Then $\cC_{D_P}(V_2,\Phi_\ell)$ has parameters
\[
[\,204-3t+\ell,\ 18,\ \ge d]_2,
\]
where
$
d=\min\{88-2t,\ 86-2t+\lfloor 2\ell/3\rfloor\}.
$
Moreover, if $t\le 5$, then $d(\cC_{D_P}(V_2,\Phi_\ell))=d$.
\end{theorem}

\begin{proof}
The length and the dimension are given by Corollary~\ref{cor:dim}. By Corollary~\ref{cor:param}(2), we have
\[
d(\cC_{D_P}(V_2,\Phi_\ell))=\min\Bigl\{d(\cC_{D_P}(\{\mathbf 0\})),\ \min\bigl\{\mu_{D_P}(\mathbf s)+\wt(\Phi_\ell(\mathbf s)):\, \mathbf s\in V_2\setminus\{\mathbf 0\}\bigr\}\Bigr\}.
\]%
 Since every $\mathbf s\in V_2$ has $s_3=0$, applying Lemma~\ref{lem:deletion}(1) to the block $D_3$ gives that removing the triplets in $P$ from $D$ 
lowers the weight of every codeword $\mathbf c_D(a,b,\mathbf s)$ with $\mathbf s\in V_2$ by at most $2t$. 
Combining with Corollary~\ref{cor:cosets} and Lemma~\ref{lem:tails}(1), 
we have $d(\cC_{D_P}(\{\mathbf 0\}))\ge 88-2t$, and $\mu_{D_P}(\mathbf s)\ge 86-2t$ and 
$\wt(\Phi_\ell(\mathbf s))\ge\lfloor 2\ell/3\rfloor$ for every nonzero $\mathbf s\in V_2$. 
Therefore, the lower bound $d$ follows.

It remains to prove the equality for $t\le 5$. 
By Lemma~\ref{lem:tails}(1), there is a nonzero $\mathbf s\in V_2$ with $\wt(\Phi_\ell(\mathbf s))=\lfloor 2\ell/3\rfloor$. 
Let $i_3\in\{0,1,2\}$ be the index with $s_{i_3}=0$. 
Since some cyclic shift of $(6,14,14,14,14)$ in Table~\ref{tab:split} must have the entry $6$ at $i_3$, 
it follows from \eqref{eq:weight} that there is a codeword $\mathbf c_D(a',b',\mathbf s)$ of weight $102-2(14+14-6-14)=86$. 
Note also that the weight vector $(10,10,10,14,14)$ in Table~\ref{tab:split} gives a codeword $\mathbf c_D(a,b,\mathbf 0)$ of weight $2(10+10+10+14)=88$. 
Since $w_3=14$ in both weight vectors, we know that $v_{a,b}$ and $v_{a',b'}$ have exactly three zeros on $\cO_3$. 
For an integer $\nu_0$, let $\cZ+\nu_0$ be the set of triplets in $\cO_3$ with indices $(\nu+\nu_0)\bmod 17$ for $\nu\in\cZ$. 
As in the first symmetry in Section~\ref{sec:split}, with $\alpha^{-5\nu_0}$ in place of $\alpha$, 
the function $v_{a\alpha^{-5\nu_0},b\alpha^{5\nu_0}}$ vanishes at $x$ exactly when $v_{a,b}$ vanishes at $\alpha^{-5\nu_0}x$. 
Since multiplication by $\alpha^5\in H$ fixes every block and maps the triplet $\nu$ in $\cO_3$ to $\nu+1$, 
replacing $(a,b)$ by $(a\alpha^{-5\nu_0},b\alpha^{5\nu_0})$ also keeps the weight vector and replaces $\cZ$ by $\cZ+\nu_0$. 
Since $3t\le 15<17$, at most $3t$ of the sets $\cZ+\nu_0$ with $0\le\nu_0<17$ meet $P$  
and the same holds for the zero set of $v_{a',b'}$ on $\cO_3$. 
Replacing $(a,b)$ by $(a\alpha^{-5\nu_0},b\alpha^{5\nu_0})$ for a suitable $\nu_0$, and $(a',b')$ similarly, 
we may assume that $v_{a,b}$ and $v_{a',b'}$ are nonzero at all triplets in $P$. 
By Lemma~\ref{lem:deletion}(1), removing the triplets in $P$ from $D$ lowers the weights of both codewords by exactly $2t$. 
Hence, $\cC_{D_P}(V_2,\Phi_\ell)$ contains codewords of weights $88-2t$ and $86-2t+\lfloor 2\ell/3\rfloor$, 
$i.e.,$ $d(\cC_{D_P}(V_2,\Phi_\ell))=d$.
\end{proof}

With Lemma~\ref{lem:deletion}(2), in the codes $\cC_{D_P}(V_3,\Phi_{g,h})$ of dimension $19$, the weights of the codewords in the cosets with $s_3=1$ drop by up to three for each removed triplet. 
The distance bound therefore depends on the position of $P$ in $\cO_3$. 
In the following theorem, we distinguish three types of $P$ according to the three kinds of sets $F$ in Lemma \ref{lem:profile}.

\begin{theorem}\label{thm:k19}
Let $P\subseteq\cO_3$ with $|P|=t\le 12$ and let $g,h\ge 0$. Let
\[
(z_2,z_4)=\left\{{\renewcommand{\arraystretch}{1.2}\begin{array}{@{}l@{\hspace{1em}}l@{\hspace{2em}}r@{}}(4,2), & \text{for every $P$} & \text{\textup{(Type~I)}},\\ (3,2), & \text{if $P\subseteq Z(\gamma,0)$ for some $\gamma\in\F_{256}^\times$} & \text{\textup{(Type~II)}},\\ (2,1), & \text{if $P=\{\nu,\nu'\}$ with $\nu-\nu'\equiv\pm1,\pm4,\pm6$ or $\pm7\pmod{17}$} & \text{\textup{(Type~III)}},\end{array}}\right.
\]
where each of the corresponding pairs $(z_2,z_4)$ may be used if $P$ has several types simultaneously. 
Then $\cC_{D_P}(V_3,\Phi_{g,h})$ has parameters
\[
[\,204-3t+g+h,\ 19,\ \ge d]_2,
\]
where
\begin{equation}\label{eq:d19}
d=\min\Bigl\{\,88-2t,\ 86-2t+\Bigl\lfloor\frac h2\Bigr\rfloor,\ 86-t-2\min\{t,z_2\}+g+h',\ 84-t-2\min\{t,z_4\}+g+h\,\Bigr\} 
\end{equation}
and $h'=\lfloor h/4\rfloor+\lfloor (h+1)/4\rfloor$. 
Moreover, if $t\le 1$, then $d(\cC_{D_P}(V_3,\Phi_{g,h}))=d$.
\end{theorem}

\begin{proof}
Again, the length and the dimension are given by Corollary~\ref{cor:dim}. 
For the lower bound on its minimum distance, we proceed in five steps.

\emph{Step 1. Reduction.} By Corollary~\ref{cor:param}(2), we have
\[
d(\cC_{D_P}(V_3,\Phi_{g,h}))=\min\Bigl\{d(\cC_{D_P}(\{\mathbf 0\})),\ \min\bigl\{\mu_{D_P}(\mathbf s)+\wt(\Phi_{g,h}(\mathbf s)):\, \mathbf s\in V_3\setminus\{\mathbf 0\}\bigr\}\Bigr\}.
\]%
By Lemma~\ref{lem:tails}(2), it suffices to show that $d(\cC_{D_P}(\{\mathbf 0\}))\ge 88-2t$ and that, for every nonzero $\mathbf s\in V_3$,
\[
\mu_{D_P}(\mathbf s)\ge\begin{cases}86-2t, & \text{if } \wt(\mathbf s)=2,\ s_3=0,\\ 86-t-2\min\{t,z_2\}, & \text{if } \wt(\mathbf s)=2,\ s_3=1,\\ 84-t-2\min\{t,z_4\}, & \text{if } \mathbf s=(1,1,1,1).\end{cases}
\]%
We fix a set $F$ with $P\subseteq F\subseteq\cO_3$ as follows. For Type~I, $F=\cO_3$. For Type~II, $F=Z(\gamma,0)\cap\cO_3$, where $\gamma\in\F_{256}^\times$ satisfies $P\subseteq Z(\gamma,0)$. By Lemma~\ref{lem:Kr}(2), we have $\wt(\mathbf v_{\gamma,0})=64$, and $(12,12,12,12,16)$ is the only representative of weight $64$ in Table~\ref{tab:split}. Hence, $w_3(\gamma,0)\ge 12$, and $|F|=17-w_3(\gamma,0)\le 5$. For Type~III, $F=P$.

\emph{Step 2. The codeword with $a=b=0$.} Let $\mathbf s\in V_3$ be nonzero. 
The coordinates of $\mathbf c_{D_P}(0,0,\mathbf s)$ in each block $D_i\cap D_P$ all equal $s_i$. 
It implies that 
\[
\wt(\mathbf c_{D_P}(0,0,\mathbf s))=\begin{cases}102, & \text{if } \wt(\mathbf s)=2,\ s_3=0,\\ 3(34-t), & \text{if } \wt(\mathbf s)=2,\ s_3=1,\\ 3(68-t), & \text{if } \mathbf s=(1,1,1,1).\end{cases}
\]
If $s_3=0$, then $102\ge 86-2t$. If $\mathbf s=(1,1,1,1)$, then $3(68-t)\ge 84-t$, since $t\le 60$. If $\wt(\mathbf s)=2$ and $s_3=1$, then
\[
3(34-t)-\bigl(86-t-2\min\{t,z_2\}\bigr)=2\bigl(8-t+\min\{t,z_2\}\bigr).
\]
This is $16$ if $t\le z_2$ and $2(8+z_2-t)$ otherwise. For Types~II and~III, we have $t\le|F|\le 5$ by Step 1 and the difference is positive. 
For Type~I, we have $z_2=4$ and the difference is nonnegative exactly for the hypothesis $t\le 12$. 

\emph{Step 3. The code $\cC_{D_P}(\{\mathbf 0\})$ and the cosets with $s_3=0$.} From now on, let $(a,b)\ne(0,0)$, and let $f=\wt(\mathbf c_D(a,b,\mathbf s))$. 
In combination with Lemma~\ref{lem:deletion}(1) and Corollary~\ref{cor:cosets}, 
we deduce that $\wt(\mathbf c_{D_P}(a,b,\mathbf s))\ge f-2t\ge 88-2t$ for $\mathbf s=\mathbf 0$, and $\wt(\mathbf c_{D_P}(a,b,\mathbf s))\ge f-2t\ge 86-2t$ for $\wt(\mathbf s)=2$ and $s_3=0$. Together with Step~2, this proves the first two bounds in Step~1.

\emph{Step 4. The cosets with $s_3=1$.} Recall that $\cZ=Z(a,b)\cap\cO_3$. Let
\[
(f_0,z)=\begin{cases}(86,z_2), & \text{if } \wt(\mathbf s)=2,\\ (84,z_4), & \text{if } \mathbf s=(1,1,1,1).\end{cases}
\]
By Corollary~\ref{cor:cosets}, we have $f\ge f_0$, and by Corollary~\ref{cor:mod8} with $I=\{0,1,2,3\}$, 
where $|I|-2\wt(\mathbf s)=4-2\wt(\mathbf s)\equiv 0\pmod 4$, we have $f\equiv 3\wt(\mathbf s)\equiv f_0\pmod 8$. 
Hence, $(f-f_0)/2\geq 0$ and $4\mid (f-f_0)/2$. We first show that
\begin{equation}\label{eq:zeroF}
|F\cap\cZ|\le z+\frac{f-f_0}{2} 
\end{equation}
by the following cases. 
\begin{itemize}
\item For Type~I, we have $F=\cO_3$, and \eqref{eq:zeroF} coincides with Lemma~\ref{lem:profile}(1).

\item For Type~II, we have $|F|\le 5$ by Step~1. If $f=f_0$, then \eqref{eq:zeroF} follows from Lemma~\ref{lem:profile}(2) 
for $\mathbf s$ of weight two and from Lemma~\ref{lem:profile}(1) for $\mathbf s=(1,1,1,1)$. 
If $f>f_0$, then the right-hand side of \eqref{eq:zeroF} is at least $z+4\ge 6>|F|$.

\item For Type~III, we have $F=P$. For $\mathbf s$ of weight two, we have $|F\cap\cZ|\le|F|=2=z$. 
For $\mathbf s=(1,1,1,1)$ and $f=84$,  we have $|F\cap\cZ|\le 1=z$ by Lemma~\ref{lem:profile}(3). 
For $\mathbf s=(1,1,1,1)$ and $f>84$, 
the right-hand side of \eqref{eq:zeroF} is at least $1+4=5>|F|$.
\end{itemize}
Using Lemma~\ref{lem:deletion}(2), we now arrive at 
\[
\begin{aligned}
\wt(\mathbf c_{D_P}(a,b,\mathbf s))\ &\ge\ f-t-2\min\bigl\{t,|F\cap\cZ|\bigr\}\ \geq \ f_0-t-2\min\{t,z\}.
\end{aligned}
\]
The second inequality follows from \eqref{eq:zeroF}, which gives $\min\{t,|F\cap\cZ|\}\le\min\{t,z\}+(f-f_0)/2$. 
Together with Step~2, this proves the last two bounds in Step~1. Since Step~3 proves the first two bounds in Step~1, 
we obtain the lower bound $d$ in \eqref{eq:d19}.

\emph{Step 5. Equality for $t\le 1$.} For $t\le 1$, we have $\min\{t,z_2\}=\min\{t,z_4\}=t$ for every type of $P$. 
We argue as in the proof of Theorem~\ref{thm:k18}, now with four codewords $\mathbf c_D(a,b,\mathbf s)$ with $(a,b)\ne(0,0)$, 
and we only describe the differences. By Lemma~\ref{lem:tails}(2), there are $\mathbf s'$ and $\mathbf s''$ of weight two with $s'_3=0$, $s''_3=1$, 
$\wt(\Phi_{g,h}(\mathbf s'))=\lfloor h/2\rfloor$, and $\wt(\Phi_{g,h}(\mathbf s''))=g+h'$. 
By Corollary~\ref{cor:cosets}, there are such codewords of weights $88$ and $86$ with $\mathbf s=\mathbf 0$ and $\mathbf s=\mathbf s'$. 
By \eqref{eq:weight}, the weight vector in the orbit of the representative $(10,10,14,14,14)$ in Table~\ref{tab:split} whose two entries $10$ 
lie at the two indices $i\le 2$ with $s''_i=0$, and the weight vector $(15,15,15,15,11)$, which lies in the orbit of the representative $(11,15,15,15,15)$ in Table~\ref{tab:split} and has its entry $11$ at the index $4$, 
indeed give such codewords of weights $86$ and $84$ with $\mathbf s=\mathbf s''$ and $\mathbf s=(1,1,1,1)$. 
Since every entry in Table~\ref{tab:split} is at least $6$, the function $v_{a,b}$ is nonzero at 
some triplet in $\cO_3$ for the first two codewords, and since $w_3<17$ in the last two weight vectors, 
it has a zero on $\cO_3$ for the last two codewords. For $t=1$, let $P=\{\nu_1\}$. 
The shift in the proof of Theorem~\ref{thm:k18} allows us to assume that $v_{a,b}$ is 
nonzero at $\nu_1$ for the first two codewords and vanishes at $\nu_1$ for the last two. 
By Lemma~\ref{lem:deletion}, their weights become $86$, $84$, $83$ and $81$. 
For $t\le 1$, adding the auxiliary parts gives codewords of $\cC_{D_P}(V_3,\Phi_{g,h})$ 
whose weights are the four terms of \eqref{eq:d19}. Hence, $d(\cC_{D_P}(V_3,\Phi_{g,h}))=d$.
\end{proof}

\subsection{38 improved binary codes compared to Grassl's code table}\label{sec:compare}

Using Theorems~\ref{thm:k18} and~\ref{thm:k19}, we directly obtain $38$ binary codes in 
Tables~\ref{tab:k18} and~\ref{tab:k19}, whose minimum distances improve the corresponding lower bounds on $d(n,k)$ in the code table \cite{Grassl2026}. 
In both tables, $\Delta$ is the difference between the minimum distance of each code and the lower bound in \cite{Grassl2026}, 
the columns $t$, $\ell$, $g$ and $h$ give the parameters of Theorems~\ref{thm:k18} and~\ref{thm:k19}, 
and the column Type gives the type of $P$ used in Theorem~\ref{thm:k19}.
Finally, the column $P$ gives the set $P\subseteq\cO_3$ with $|P|=t$ that we use, where we take 
the lexicographically smallest set of the indices $\nu$ in each case. 
Moreover, we have the following remarks on the two tables. 
\begin{itemize}
    \item In Table~\ref{tab:k18}, this is $P=\{0,1,\dots,t-1\}$. 
    Since Theorem~\ref{thm:k18} holds for every choice of the $t$ triplets, every other set $P$ with $|P|=t$ gives a code with the same parameters. 
    For all codes in Table~\ref{tab:k18}, we have $t\le 3$, and hence their minimum distances are exactly the lower bounds established in Theorem~\ref{thm:k18}. 
    
    \item In Table~\ref{tab:k19}, we take the smallest set of the listed type, 
    namely $P=\{0,1,\dots,t-1\}$ for $t\le 3$, $P=\{0,1,2,6\}$ for $t=4$ and $P=\{0,1,2,6,13\}$ for $t=5$, 
    where $\{0,1,2,6,13\}=Z(\alpha^{43},0)\cap\cO_3$.
    Since Theorem~\ref{thm:k19} holds for every set $P$ of the given type, 
    every other set of the listed type gives a code with the same lower bound $d$, and in the $15$ cases with $t\le 1$, the minimum distance equals $d$.

    \item For Nos.~14--23 in Table~\ref{tab:k19}, where $t\ge 2$, the lower bound $d$ of Theorem~\ref{thm:k19} 
    already gives the improvements over \cite{Grassl2026}. 
    Moreover, given the specific sets $P$ used, we verify that the minimum distances of these ten codes are also 
    exactly the lower bounds $d$ given by Theorem~\ref{thm:k19}. 
    As a result, we omit the symbol ``$\ge$'' in Table~\ref{tab:k19}.
\end{itemize}

\begin{table}[ht]
\centering
\caption{$13$ improved binary codes of dimension $18$ from Theorem~\ref{thm:k18}}\label{tab:k18}
\small
\setlength{\tabcolsep}{9pt}
\begin{tabular}{@{}rcccccl@{}}
\toprule
No. & Parameters & Lower bound in \cite{Grassl2026} & $\Delta$ & $t$ & $\ell$ & $P$\\
\midrule
1 & $[197,18,81]_2$ & 80 & $+1$ & 3 & 2 & $\{0,1,2\}$\\
2 & $[198,18,82]_2$ & 80 & $+2$ & 2 & 0 & $\{0,1\}$\\
3 & $[199,18,82]_2$ & 80 & $+2$ & 2 & 1 & $\{0,1\}$\\
4 & $[200,18,83]_2$ & 81 & $+2$ & 2 & 2 & $\{0,1\}$\\
5 & $[201,18,84]_2$ & 82 & $+2$ & 1 & 0 & $\{0\}$\\
6 & $[202,18,84]_2$ & 82 & $+2$ & 1 & 1 & $\{0\}$\\
7 & $[203,18,85]_2$ & 83 & $+2$ & 1 & 2 & $\{0\}$\\
8 & $[204,18,86]_2$ & 84 & $+2$ & 0 & 0 & $\emptyset$\\
9 & $[205,18,86]_2$ & 84 & $+2$ & 0 & 1 & $\emptyset$\\
10 & $[206,18,87]_2$ & 85 & $+2$ & 0 & 2 & $\emptyset$\\
11 & $[207,18,88]_2$ & 86 & $+2$ & 0 & 3 & $\emptyset$\\
12 & $[208,18,88]_2$ & 86 & $+2$ & 0 & 4 & $\emptyset$\\
13 & $[209,18,88]_2$ & 87 & $+1$ & 0 & 5 & $\emptyset$\\
\bottomrule
\end{tabular}
\end{table}

\begin{table}[ht]
\centering
\caption{$25$ improved binary codes of dimension $19$ from Theorem~\ref{thm:k19}}\label{tab:k19}
\small
\setlength{\tabcolsep}{7pt}
\begin{tabular}{@{}rcccccccll@{}}
\toprule
No. & Parameters & Lower bound in \cite{Grassl2026} & $\Delta$ & $t$ & $g$ & $h$ & Type & $P$\\
\midrule
14 & $[189,19,75]_2$ & 74 & $+1$ & 5 & 0 & 0 & II & $\{0,1,2,6,13\}$\\
15 & $[190,19,76]_2$ & 75 & $+1$ & 5 & 1 & 0 & II & $\{0,1,2,6,13\}$\\
16 & $[193,19,77]_2$ & 76 & $+1$ & 4 & 1 & 0 & II & $\{0,1,2,6\}$\\
17 & $[194,19,78]_2$ & 76 & $+2$ & 4 & 2 & 0 & II & $\{0,1,2,6\}$\\
18 & $[195,19,78]_2$ & 77 & $+1$ & 4 & 2 & 1 & II & $\{0,1,2,6\}$\\
19 & $[197,19,79]_2$ & 78 & $+1$ & 3 & 2 & 0 & I & $\{0,1,2\}$\\
20 & $[198,19,80]_2$ & 79 & $+1$ & 2 & 0 & 0 & III & $\{0,1\}$\\
21 & $[199,19,81]_2$ & 80 & $+1$ & 2 & 1 & 0 & III & $\{0,1\}$\\
22 & $[200,19,82]_2$ & 80 & $+2$ & 2 & 2 & 0 & III & $\{0,1\}$\\
23 & $[201,19,82]_2$ & 80 & $+2$ & 2 & 2 & 1 & III & $\{0,1\}$\\
24 & $[202,19,82]_2$ & 80 & $+2$ & 1 & 0 & 1 & I & $\{0\}$\\
25 & $[203,19,83]_2$ & 81 & $+2$ & 1 & 0 & 2 & I & $\{0\}$\\
26 & $[204,19,84]_2$ & 82 & $+2$ & 0 & 0 & 0 & I & $\emptyset$\\
27 & $[205,19,85]_2$ & 82 & $+3$ & 0 & 0 & 1 & I & $\emptyset$\\
28 & $[206,19,86]_2$ & 83 & $+3$ & 0 & 0 & 2 & I & $\emptyset$\\
29 & $[207,19,87]_2$ & 84 & $+3$ & 0 & 0 & 3 & I & $\emptyset$\\
30 & $[208,19,88]_2$ & 84 & $+4$ & 0 & 0 & 4 & I & $\emptyset$\\
31 & $[209,19,88]_2$ & 84 & $+4$ & 0 & 0 & 5 & I & $\emptyset$\\
32 & $[210,19,88]_2$ & 84 & $+4$ & 0 & 0 & 6 & I & $\emptyset$\\
33 & $[211,19,88]_2$ & 84 & $+4$ & 0 & 0 & 7 & I & $\emptyset$\\
34 & $[212,19,88]_2$ & 84 & $+4$ & 0 & 0 & 8 & I & $\emptyset$\\
35 & $[213,19,88]_2$ & 85 & $+3$ & 0 & 0 & 9 & I & $\emptyset$\\
36 & $[214,19,88]_2$ & 86 & $+2$ & 0 & 0 & 10 & I & $\emptyset$\\
37 & $[215,19,88]_2$ & 86 & $+2$ & 0 & 0 & 11 & I & $\emptyset$\\
38 & $[216,19,88]_2$ & 87 & $+1$ & 0 & 0 & 12 & I & $\emptyset$\\
\bottomrule
\end{tabular}
\end{table}

\section{Conclusion}\label{sec:conclusion}

In this paper, we enlarged the dual code $\cC_0$ of the Melas code by vectors that are constant on the cosets of a multiplicative subgroup, 
and we obtained the codes $\cC_D(V,\Phi)$ by puncturing and a generalized Construction~X. 
The weights of their codewords are determined by the partial Kloosterman sums over the cosets. 
From the congruence of these sums modulo $16$ for every $r\ge 2$ and their joint distribution for $r=2$, 
we derived two explicit families of binary codes of dimensions $18$ and $19$ with closed-form and tight lower bounds on their minimum distances.

These two families directly give $38$ explicit binary codes of lengths $189\le n\le 216$ whose minimum distances exceed the best known lower bounds 
in Grassl's code table \cite{Grassl2026} by $4$ in $5$ cases, by $3$ in $4$ cases, by $2$ in $19$ cases, and by $1$ in $10$ cases. 
All of these codes are obtained simply by choosing the parameters in Theorems~\ref{thm:k18} and~\ref{thm:k19}, 
and their improvements follow from the closed-form bounds without enumerating the codewords of each code.

\section*{Acknowledgements} 
This research was supported by Nanyang Technological University under Research Grant 04INS000047C230 and 
by the National Natural Science Foundation of China under Grant Nos. 12526612, 126011020, and 12571573. 
During the preparation of this manuscript, the authors
used Claude Opus 5.5 (Anthropic) to assist with the literature survey, language polishing, and computational verification of the
examples. The authors take full responsibility for all statements, proofs, and claims of originality in this paper.

\section*{Data availability} The generator matrices of all the $38$ binary codes listed in Tables~\ref{tab:k18} and~\ref{tab:k19} 
are available at \url{https://ahu-coding.github.io/code6/}.

\end{document}